\documentclass[11pt]{article}

\usepackage[margin=0.8in]{geometry}

\usepackage{amsmath,amssymb}
\usepackage{upgreek}

\usepackage{graphicx}
\usepackage{booktabs}
\usepackage{array}
\usepackage{caption}

\usepackage[numbers,sort&compress]{natbib}
\usepackage[colorlinks=true,
            citecolor=blue,
            linkcolor=blue,
            urlcolor=blue]{hyperref}

\usepackage{soul}
\usepackage{xparse}

\graphicspath{{Figures/}}

\usepackage{xr}
\makeatletter
\newcommand*{\addFileDependency}[1]{%
  \typeout{(#1)}\@addtofilelist{#1}\IfFileExists{#1}{}{\typeout{No file #1.}}}
\makeatother
\newcommand*{\myexternaldocument}[2][]{%
  \externaldocument[#1]{#2}\addFileDependency{#2.tex}\addFileDependency{#2.aux}}
\myexternaldocument[SI-]{SI_arxiv}   

\title{
A Spontaneous Cavitation Instability Reveals
Rate-Dependent Mechanics of Soft Viscoelastic Solids
}

\author{
Junyoung Kim$^{1}$,
Rui Huang$^{1,2}$,
Jinlong Guo$^{1}$,
Krishnaswamy Ravi-Chandar$^{1}$,
Jin Yang$^{1,2,*}$
}

\date{}

\begin{document}

\maketitle

\begin{center}
\small
$^{1}$Department of Aerospace Engineering and
Engineering Mechanics,
The University of Texas at Austin,
Austin, TX 78712, USA

\vspace{3pt}

$^{2}$Texas Materials Institute,
The University of Texas at Austin,
Austin, TX 78712, USA

\vspace{3pt}

$^*$Corresponding author:
jin.yang@austin.utexas.edu
\end{center}

\begin{abstract}
Soft viscoelastic solids exhibit strongly rate-dependent mechanical behavior, yet connecting their quasistatic response to transient, finite-deformation dynamics remains challenging. Here, we demonstrate that evaporation-induced cavitation provides an intrinsic rate switch, transforming slow diffusion-controlled loading into rapid inertial deformation. A liquid inclusion embedded in a soft solid gradually shrinks over hours, developing hydrostatic tension until spontaneous cavitation triggers rapid cavity expansion over tens to hundreds of microseconds. This transition increases the local strain rate from approximately \(10^{-4}\)–\(10^{-3}\) to $10^4$–$10^5$ s$^{-1}$. We combine the measurements of cavity expansion with a finite-deformation viscoelastic model to characterize the rate-dependent response of four polydimethylsiloxane (PDMS) formulations. Conventional oscillatory shear rheometry, extended through time–temperature superposition, provides complementary information about their broadband linear viscoelastic response. By integrating the relaxation processes identified from rheometry and EIC within a generalized Maxwell framework, we reconstruct frequency-dependent storage and loss moduli over widely separated time scales. These findings establish spontaneous cavitation as a means of probing transient mechanics and demonstrate how complementary measurements across widely separated time scales can provide a unified constitutive description of viscoelastic solids.
\end{abstract}

\noindent
\textbf{Keywords:}
Viscoelasticity; Cavitation;
High-rate characterization;
Soft materials; Rheology \\

Soft materials exhibit strongly time-dependent mechanical behavior, with their apparent stiffness, dissipation, and failure response governed by the competition between the imposed loading time scale and intrinsic material relaxation processes. This rate dependence is particularly important in applications involving impact biomechanics, soft robotics, and energy-based biomedical technologies, where loading conditions range from slow, sustained deformation to rapid, impulsive events \cite{zhu2017mechanical,bremer2024ballistic}. Conventional mechanical testing has been highly successful in the quasistatic and intermediate-rate regimes \cite{sacks2000biaxial,sacks2003multiaxial,shiwarski20203d,corti2022biaxial,summey2023open,pearce2022combining,pearce2024evaluation,madariaga2026affordable}, but extending constitutive characterization to strain rates above \(10^3~\mathrm{s^{-1}}\) remains difficult \cite{navindaran2023techniques}. At such rates, inertia and stress-wave propagation become inseparable from the material response, while the low wave speeds, large deformation, and strong viscoelasticity of soft solids complicate simultaneous measurements of stress and strain \cite{song2005split,vanSligtenhorst2006,Zhang2011,Trexler2011,albrecht2013characterization,subhash2014cavitation,khatam2014dynamic,yang2023review}. A central challenge is therefore to establish a unified description of the viscoelastic response across widely separated loading rates, particularly by resolving short-time relaxation processes that are difficult to characterize using conventional mechanical testing.

Cavitation offers a means of accessing extreme-rate deformation through rapid cavity expansion over microsecond-to-millisecond time scales \cite{dollet2019bubble,barney2020cavitation,garbin2026bubble}. Needle-induced cavitation and volume-controlled cavity expansion probe quasistatic to intermediate-rate behavior \cite{zimberlin2007cavitation,kundu2009cavitation,chockalingam2021probing,raayai2019intimate,mijailovic2021localized,varner2023elasticity}, whereas ballistic, laser-induced, and ultrasound-induced cavitation access dynamic and extreme-rate regimes \cite{milner2019device,milner2021dynamic,estrada2018high,yang2020extracting,mancia2021acoustic}. However, these approaches may introduce additional mechanical or thermal effects. Needle-based methods can generate residual deformation or weak interfaces \cite{barney2019residual,song2022needle}, while laser- and ultrasound-driven cavitation may involve plasma formation, localized heating, shock waves, or

\noindent external acoustic forcing \cite{liang2022comprehensive,zhong2020model}. Such effects complicate the isolation of intrinsic material behavior from the cavitation-generation process. 

Here, we use evaporation-induced cavitation (EIC) to create a fundamentally different loading pathway. A liquid inclusion embedded within a soft solid gradually loses mass through evaporation and diffusion, producing slow deformation and an increasingly metastable liquid state \cite{duan2012evaporation,milner2017creasing,bruning2019turning}. Because this evolution occurs over hours, the surrounding viscoelastic solid has sufficient time to relax and remains close to static equilibrium. Once a critical state is reached, spontaneous cavitation of the liquid abruptly transforms the slowly loaded system into an inertia-dominated transient response occurring over tens to hundreds of microseconds. EIC therefore provides a mechanism for switching the loading rate through a cavitation instability of the embedded liquid, driving the surrounding solid from quasistatic, diffusion-controlled deformation into a transient dynamic regime governed by inertia, elasticity, and viscoelastic relaxation. This switch enables probing of the material responses at rates of approximately seven to eight orders of magnitude apart within the same experiment.  

We exploit this rate switch to interrogate the rate-dependent mechanics of polydimethylsiloxane (PDMS) over widely separated time scales. A finite-deformation viscoelastic framework couples cavity dynamics to a generalized Maxwell constitutive model, allowing experimentally measured cavity radius histories to be inverted for transient material response. Across four PDMS formulations, the model captures both oscillatory and overdamped inertial cavitation dynamics, revealing the competition among inertia, elasticity, and viscous dissipation. Independent oscillatory shear rheometry anchors the low-rate response, whereas EIC accesses characteristic deformation rates of approximately \(10^4\)–\(10^5~\mathrm{s^{-1}}\). 
Combining conventional rheometry with EIC allows us to characterize viscoelastic responses over widely separated time scales, including relaxation processes that remain active during rapid cavity expansion. More broadly, our results establish spontaneous cavitation as a route for connecting relaxed and transient, non-equilibrium mechanics within a single experimental framework.

\section*{Results}

\subsection*{Spontaneous cavitation bridges slow loading and transient inertial deformation}
\label{sec:result_slow_regime}

\begin{figure}[h!] 
    \centering
    \includegraphics[width=0.84 \linewidth]{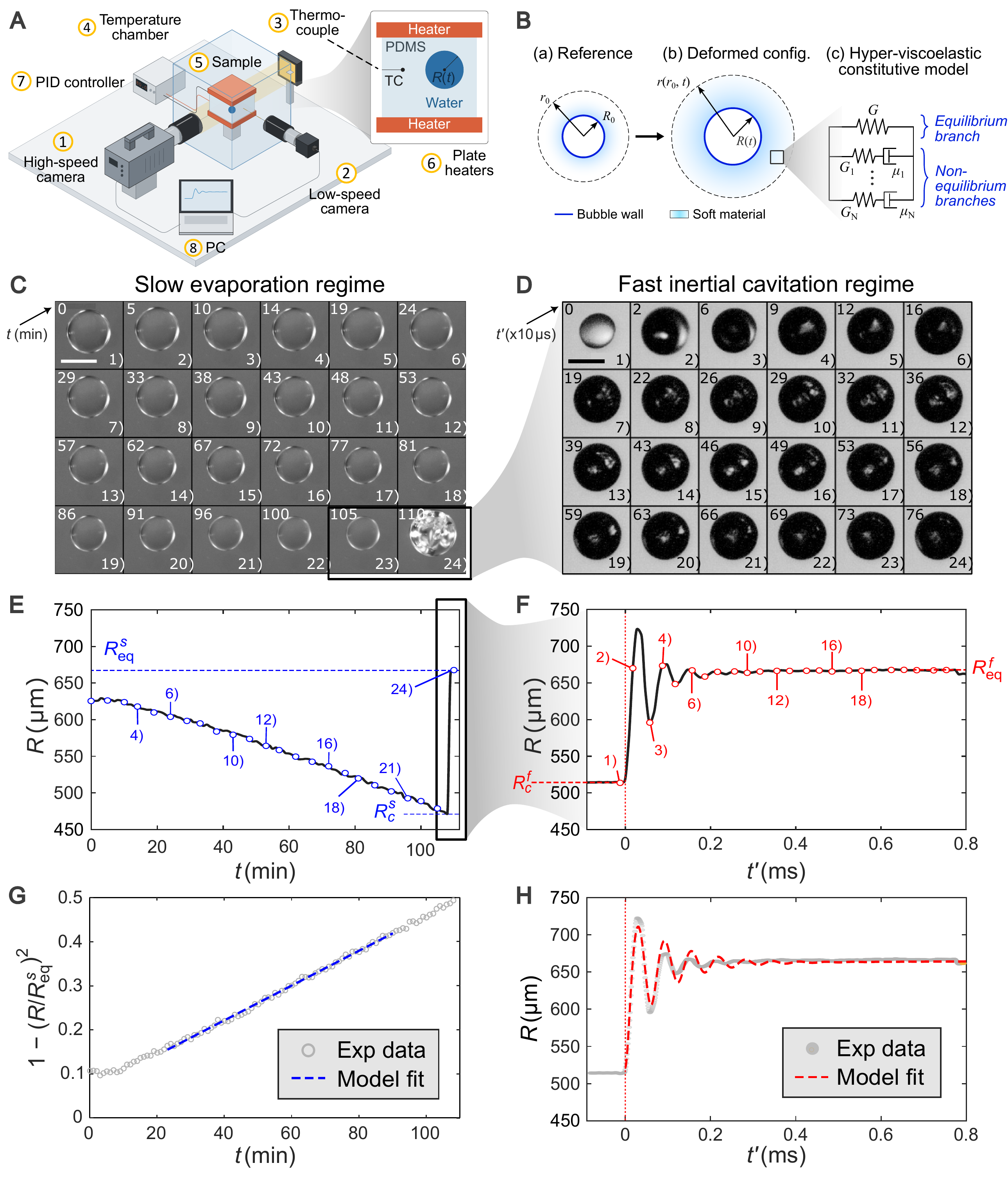} 
    \caption{\scriptsize \textbf{Evaporation-induced cavitation (EIC) provides an intrinsic rate switch from slow diffusion-controlled loading to transient inertial deformation.} (A) Experimental setup for EIC measurements, incorporating a temperature-controlled chamber, high-speed imaging, and low-speed imaging to capture the distinct loading regimes. A water inclusion embedded in polydimethylsiloxane (PDMS) gradually shrinks through evaporation and diffusion until spontaneous cavitation occurs. (B) Schematic of the reference and deformed configurations, together with the generalized Maxwell constitutive model used to describe the finite-deformation viscoelastic response of the surrounding solid. The model comprises an equilibrium elastic branch in parallel with non-equilibrium Maxwell branches. (C) Representative time-lapse images showing the slow shrinkage of a water inclusion in 10:1 PDMS over approximately 110 min. (D) High-speed image sequence capturing rapid cavity expansion and subsequent damped oscillations following spontaneous cavitation. (E) Experimentally measured inclusion-radius evolution during slow evaporation, showing gradual shrinkage from the initial inclusion radius $R_{\mathrm{eq}}^s$ to the critical radius \(R_c^s\) before the onset of cavitation. (F) Corresponding transient cavity-radius history following cavitation, illustrating rapid expansion and damped oscillations toward the equilibrium radius \(R_{\mathrm{eq}}^f\).  (G) Comparison between the experimentally measured slow-stage evolution and the diffusion-model prediction, expressed in terms of \(1-(R/R_{\mathrm{eq}}^s)^2\). (H) Comparison between the measured transient cavity-radius history and predictions from the coupled bubble-dynamics and finite-deformation viscoelastic model. Together, these observations demonstrate how a spontaneous cavitation instability connects mechanical responses occurring over hours and microseconds within the same material system. The slight differences in \(R_c\) and \(R_{\mathrm{eq}}\) between (E) and (F) arise from independent radius measurements obtained using two cameras with different viewing perspectives. }
    \label{fig:img_seq_sph}
\end{figure}

Figure~\ref{fig:img_seq_sph} illustrates the two distinct stages of evaporation-induced cavitation (EIC) in a representative 10:1 PDMS specimen. A water inclusion embedded in the PDMS matrix is maintained at $80\,^\circ\mathrm{C}$ (Fig.~\ref{fig:img_seq_sph}A). Its gradual shrinkage is
recorded using low-speed imaging, whereas the rapid cavity expansion following spontaneous cavitation is captured using high-speed imaging. The deformation of the surrounding solid is described by a finite-deformation generalized Maxwell model consisting of an equilibrium elastic branch in parallel with non-equilibrium Maxwell branches (Fig.~\ref{fig:img_seq_sph}B).
This model allows the separation of time scales associated with the intrinsic relaxation processes.

\begin{figure}[h!] 
    \centering
    \includegraphics[width=0.84\linewidth]{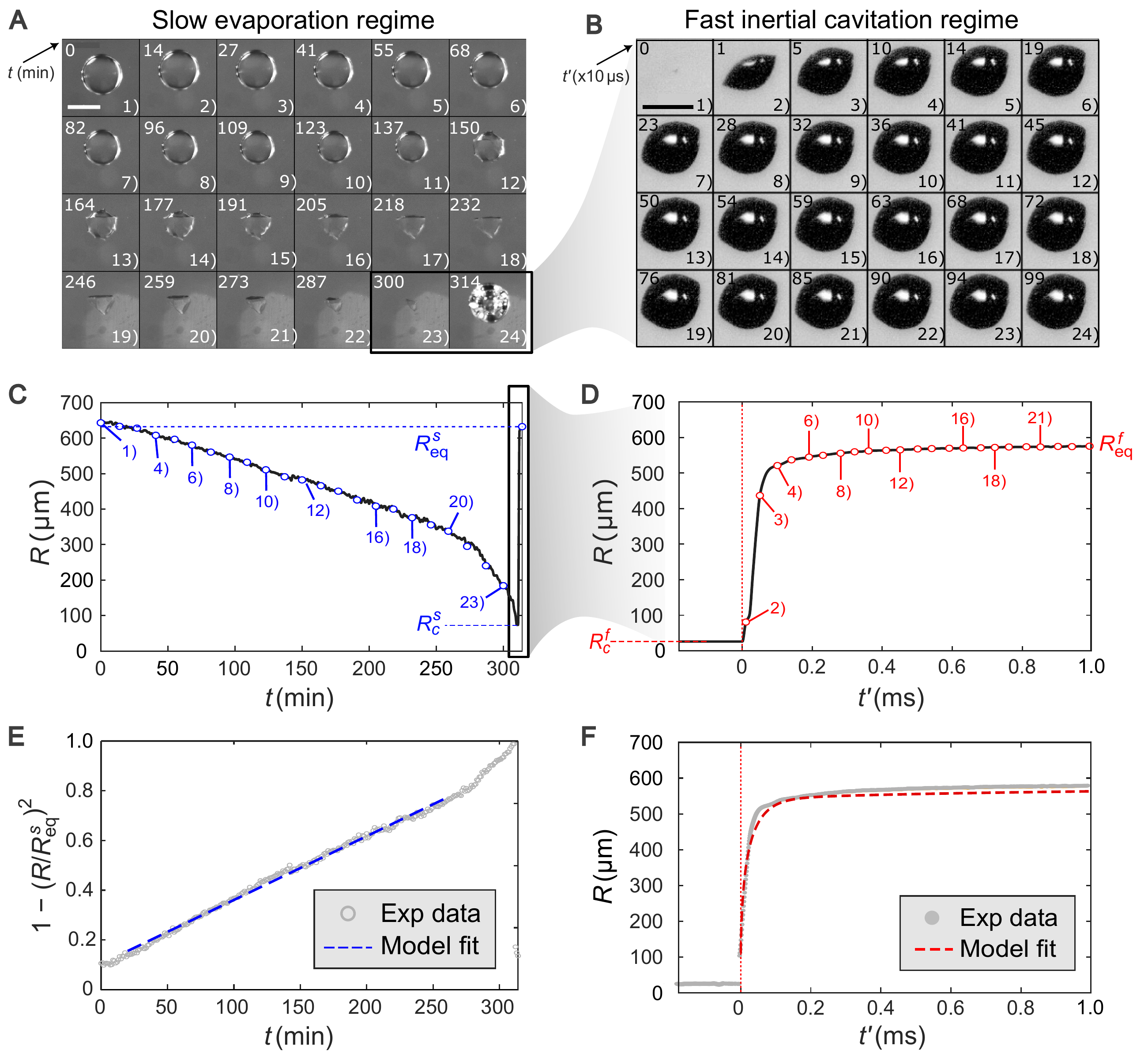} 
    \caption{\small \textbf{Material-dependent cavity deformation and transient dynamics during evaporation-induced cavitation in 17.5:1 PDMS.} (A) Time-lapse images showing the gradual contraction of an embedded water inclusion over approximately 310 min, accompanied by localized surface creasing during the later stages of evaporation. (B) High-speed image sequence capturing rapid cavity expansion following spontaneous cavitation, with relatively weak subsequent oscillations. (C) Experimentally measured inclusion-radius evolution during slow evaporation, showing pronounced contraction toward the critical radius $R_c^s$. (D) Corresponding transient cavity-radius history following cavitation, showing rapid expansion and a strongly damped approach toward the equilibrium radius $R_{\mathrm{eq}}^f$. (E) Comparison between the measured slow-stage radius evolution and the analytical diffusion model, expressed in terms of $1-(R/R_{\mathrm{eq}}^s)^2$. (F) Comparison between the measured transient cavity-radius history and predictions from the coupled bubble-dynamics and finite-deformation viscoelastic model. The slight differences in $R_c$ and $R_{\mathrm{eq}}$ between panels C and D arise from independent measurements using two cameras with different viewing perspectives.
}
    \label{fig:img_seq_nonsph}
\end{figure}
\begin{table}[h!]
  \centering
  \begin{tabular}{@{}cccccc@{}}
    \toprule
    PDMS
    & $R^s_{\mathrm{eq}}$~($\upmu$m)
    & $D_{w}$(m$^2$/s)
    & $\lambda_c$
    &  $\overline{P}_{\mathrm{cav}}$~(MPa) 
    & $\mathrm{SD}\!\left[\log_{10}|P_{\mathrm{cav}}|\right]$   \\
    \midrule
    10:1   & 512.0 $\pm$ 111.2 & 2.07 $\times 10^{-8}$ $\pm$ 3.0 $\times 10^{-9}$ & 0.676  $\pm$ 0.039  & $-$0.98   &  0.12   \\
    12:1   & 619.6 $\pm$ 184.5 & 1.84 $\times 10^{-8}$ $\pm$ 4.0 $\times 10^{-9}$ & 0.775 $\pm$ 0.038  & $-$0.29    & 0.16 \\
    17.5:1 & 541.1 $\pm$ 88.1 & 1.96 $\times 10^{-8}$ $\pm$ 5.6 $\times 10^{-9}$ & 0.347 $\pm$ 0.220  & $-$120.3    &  1.41 \\
    25:1   & 595.1 $\pm$ 162.8 & 1.81 $\times 10^{-8}$ $\pm$ 3.4 $\times 10^{-9}$ & 0.232 $\pm$ 0.153 & $-$114.9   & 1.17  \\
    \bottomrule
  \end{tabular}
  \caption{Summary of the characteristic parameters measured from evaporation-induced cavitation experiments for four PDMS   base-to-curing-agent ratios. Reported quantities include the final equilibrium cavity radius measured using the slow stage after the water droplet pops ($R^s_{\mathrm{eq}}$), fitted water diffusivity in PDMS (\(D_{w}\)), the critical circumferential stretch at spontaneous cavitation (\(\lambda_c=R^s_c/R^s_{\mathrm{eq}}\)), the mean reconstructed cavitation pressure  (\(\overline{P}_{\mathrm{cav}}\)), and the standard deviation of   \(\log_{10}|P_{\mathrm{cav}}|\). Values of \(R^s_{\mathrm{eq}}\), \(D_{w}\), and   \(\lambda_c\) are reported as mean \(\pm\) standard deviation.} 
  \label{tab:exp_params_summary}
\end{table}

During the initial stage, water diffuses from the inclusion through the surrounding PDMS because the chemical potential of water in the inclusion is higher than that in the ambient environment \cite{harley2012thermodynamic,cai2010osmotic}. As a result, the cavity gradually decreases in size while remaining approximately spherical (Fig.~\ref{fig:img_seq_sph}C). The measured cavity radius $R$ over time in
Fig.~\ref{fig:img_seq_sph}E shows that the cavity contracts slowly for approximately 110~min before reaching the critical radius $R_c^s$, at which spontaneous expansion of the cavity occurs. The characteristic time scale of inclusion shrinkage is much longer than the viscoelastic relaxation times of the surrounding PDMS, such that its mechanical response during evaporation is predominantly governed by equilibrium elasticity. The gradual shrinkage of the inclusion is consistent with a diffusion-controlled process: the measured quantity $1-(R/R_{\mathrm{eq}}^s)^2$, where $R_{\mathrm{eq}}^s$ denotes the initial inclusion radius measured using the low-speed camera, varies approximately linearly with time, in agreement with the analytical diffusion model (Fig.~\ref{fig:img_seq_sph}G). The corresponding radial velocity, rate-of-deformation tensor components, and equivalent strain-rate history during the evaporation stage are provided in the Supplementary Materials Fig.~S3.

The slow contraction of the cavity is interrupted by spontaneous nucleation of a vapor bubble within the water inclusion, leading to rapid expansion of the cavity. As shown in the high-speed image sequence (Fig.~\ref{fig:img_seq_sph}D), the cavity expands rapidly and subsequently undergoes damped oscillations. The cavity radius history in Fig.~\ref{fig:img_seq_sph}F captures the initial expansion, followed by an overshoot and damped oscillations toward the final equilibrium radius $R_{\mathrm{eq}}^f$, as measured using the high-speed camera. Unlike the preceding evaporation stage, this transient motion occurs over microsecond time scales. The bubble dynamics, coupled with the finite-deformation viscoelastic model, reproduce the principal features of the measured cavity evolution, including its oscillation amplitude and decay (Fig.~\ref{fig:img_seq_sph}H). The corresponding kinematic analysis, including the radial velocity and local equivalent strain rate during the inertial cavitation, is presented in the Supplementary Materials Section S7.2 and Fig.~S5, using the boundary strain rate defined in the Supplementary Materials Section~S2.1.

The two stages involve different mechanical responses of the same PDMS specimen. During evaporation, the PDMS deforms slowly so that the non-equilibrium viscoelastic branches in the generalized Maxwell model are fully relaxed and the deformation is described by the equilibrium elastic branch only. Following the spontaneous cavitation, the rapid change in cavity radius generates inertial motion and non-equilibrium viscoelastic deformation in the surrounding solid. Spontaneous cavitation thus provides an intrinsic transition from diffusion-controlled, nearly elastic deformation to transient high-rate viscoelastic deformation without requiring an externally imposed high-rate mechanical load. To quantify the separation between the two loading
regimes, we calculated the local equivalent strain rate at the inclusion boundary from the measured radius histories $R(t)$. Across the four PDMS formulations, the mean peak equivalent strain rates range from
$3.03\times10^{-4}$ to $8.19\times10^{-3}~\mathrm{s^{-1}}$ during evaporation and from
$1.75\times10^{4}$ to $2.19\times10^{5}~\mathrm{s^{-1}}$ after spontaneous cavitation.
Comparing the mean peak rates within each formulation reveals an increase of approximately seven to eight orders of magnitude (Supplementary Materials Table~S1).

\subsection*{Material-dependent cavity deformation and transient dynamics}
\label{sec:P_critical}
 
The cavity evolution changes considerably with PDMS formulation. Figure~\ref{fig:img_seq_nonsph} shows a representative EIC experiment in 17.5:1 PDMS, providing a comparison with the 10:1 specimen in Fig.~\ref{fig:img_seq_sph}. Although both specimens undergo slow deformation during evaporation followed by spontaneous cavitation, their deformation histories differ in both the evaporation and transient stages.

During evaporation, the water inclusion in the 17.5:1 PDMS undergoes much greater contraction than that
in the 10:1 PDMS. The representative inclusion shown in Fig.~\ref{fig:img_seq_nonsph}A continues to shrink for approximately 300~min before spontaneous cavitation. Unlike the nearly spherical inclusion in 10:1 PDMS, the shape of the inclusion becomes non-spherical after approximately 140~min, and localized creases develop on the boundary during the later stage of contraction. Such deformation is consistent with the compressive surface instability previously observed in shrinking cavities \cite{cai2010osmotic,milner2017creasing}. The effective radius nevertheless decreases
continuously toward the critical value (Fig.~\ref{fig:img_seq_nonsph}C). The normalized radius evolution remains reasonably consistent with the diffusion model (Fig.~\ref{fig:img_seq_nonsph}E), although departures from spherical symmetry become increasingly important at large contractions. The corresponding radial velocity and equivalent strain-rate histories are provided in Supplementary Materials Fig.~S4.

The subsequent transient stage also differs between the two PDMS formulations. In the 10:1 PDMS, rapid cavity
expansion is followed by damped oscillations (Fig.~\ref{fig:img_seq_sph}D,F). In contrast, the cavity in the 17.5:1 PDMS expands rapidly and approaches its final radius with little observable oscillation (Fig.~\ref{fig:img_seq_nonsph}B,D). The latter response is substantially more strongly
damped, despite the same type of spontaneous cavitation in both experiments. The associated kinematic analysis is presented in Supplementary Materials Fig.~S6, showing that the
largest local deformation rates occur during the initial rapid expansion. The cavity
deformation is governed by the combined effects of inertia, elastic restoring forces, viscoelastic
stresses, and the pressure driving expansion. The absence of pronounced oscillation in the 17.5:1 specimen therefore cannot be attributed to the stiffness or viscosity alone.

The coupled bubble-dynamics and finite-deformation viscoelastic model captures the rapid expansion
and subsequent relaxation observed in 17.5:1 PDMS (Fig.~\ref{fig:img_seq_nonsph}F), as well as the
oscillatory response of 10:1 PDMS (Fig.~\ref{fig:img_seq_sph}H). The difference between these transient responses reflects the different constitutive properties of the PDMS, thus useful for constitutive identification: their amplitudes, oscillation characteristics, and relaxation behavior constrain different aspects of the transient mechanical response.

Table~\ref{tab:exp_params_summary} summarizes the characteristic parameters obtained from all four PDMS formulations. The fitted water diffusivity $D_{w}$ remains approximately $2\times10^{-8}~\mathrm{m^2\,s^{-1}}$ across the investigated PDMS mixing ratios, suggesting relatively weak dependence of the diffusivity on PDMS formulation under the present experimental conditions. These values are approximately four times those reported by Milner et al.~\cite{milner2017creasing} at $60\,^\circ\mathrm{C}$. The higher apparent diffusivity may partly reflect the elevated experimental temperature, although its quantitative estimate also depends on the assumed water-solubility factor and ambient boundary conditions~\cite{harley2012thermodynamic}.

In contrast to the diffusivity, the critical circumferential stretch for the onset of spontaneous cavitation, $\lambda_c=R^s_c/R^s_{\mathrm{eq}}$, where $R_c^s$ denotes the inclusion radius immediately before cavitation measured using the low-speed camera, varies substantially among the PDMS formulations. The mean critical stretches are approximately 0.68 and 0.78 for the 10:1 and 12:1 specimens, respectively, whereas considerably smaller effective stretches
of approximately 0.35 and 0.23 are reached in the 17.5:1 and 25:1 specimens. The latter two formulations also exhibit greater variability, accompanied by severe cavity contraction and nonspherical deformation. For specimens exhibiting observable surface creases, the circumferential stretch at the onset of creasing is $\lambda_{\mathrm{crease}}=0.76\pm0.03$, consistent with previous experimental observations and theoretical predictions~\cite{cai2010osmotic,milner2017creasing,bruning2019turning}.
However, surface creasing is not necessarily observed in all specimens, even when the circumferential stretch falls below this value. (see Fig.~\ref{fig:img_seq_sph}). In the present study, the deformation of nonspherical cavities is characterized using an effective radius based on a spherical approximation. How surface creasing and the resulting changes in the cavity geometry influence the critical condition for spontaneous cavitation remains an open question for future investigation.

\begin{figure}[h!] 
    \centering
    \includegraphics[width=0.8 \linewidth]{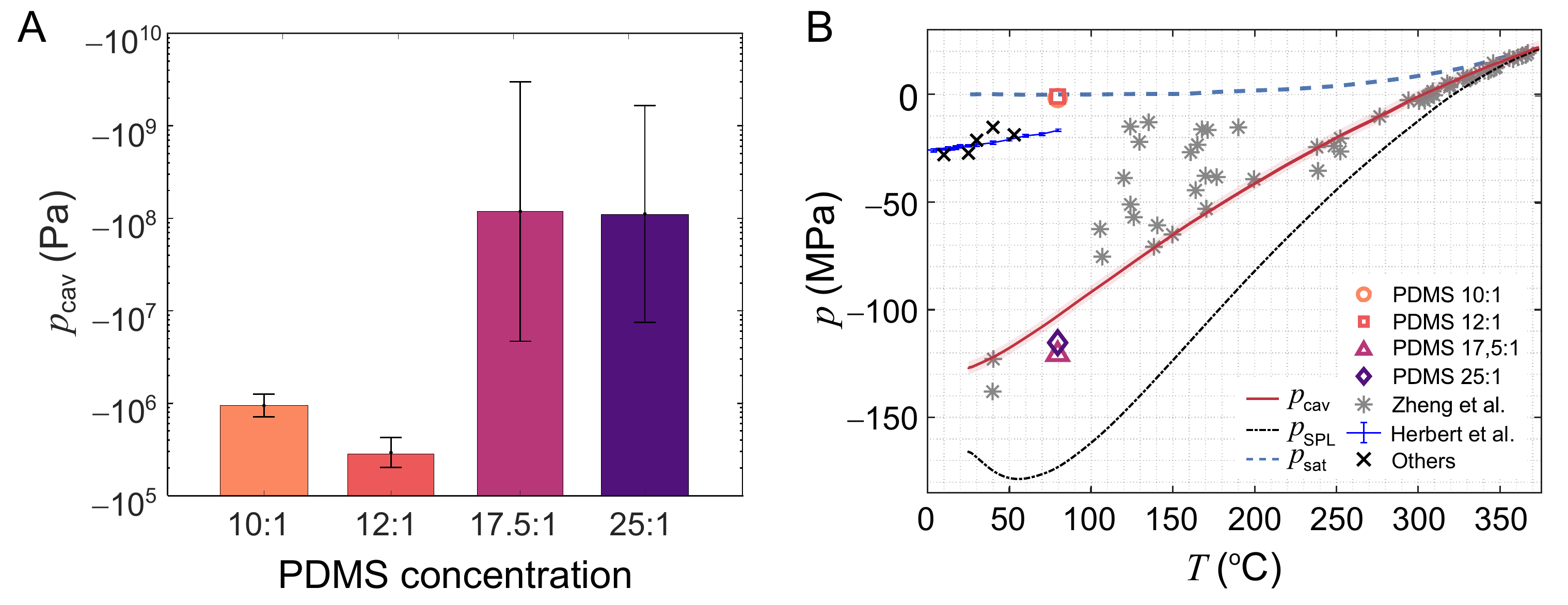} 
    \caption{\small \textbf{Reconstructed tensile state at the onset of spontaneous cavitation.} (A) Reconstructed critical cavitation pressures for four PDMS formulations; error bars indicate the variability of the reconstructed values. (B) Comparison of EIC-derived cavitation pressures with saturation pressure ($P_{\mathrm{sat}}$), predicted cavitation nucleation pressure ($P_{\mathrm{cav}}$), and the theoretical liquid spinodal pressure ($P_{\mathrm{SPL}}$) reported by Magaletti et al. \cite{magaletti2021water}, and previously published water-cavitation measurements. Gray stars denote the data of Zheng et al. \cite{zheng1991liquids}, the blue error bar denotes the measurement of Herbert et al. \cite{herbert2006cavitation}, and black crosses denote measurements from \cite{briggs1950limiting,greenspan1967radiation,henderson1980berthelot,wurster1995negative,hiro2003stagnations}. The EIC measurements span conditions from pressures near saturation to deeply metastable tensile states. }
    \label{fig:P_cav}
\end{figure}

\subsection*{Cavitation pressure and metastability of confined water}

The critical radii for spontaneous cavitation measured during EIC provide an estimate of the negative pressure in the liquid inclusion immediately before bubble nucleation. We calculate the cavitation pressure $P_{\mathrm{cav}}$ using the quasi-static mechanical relation in Eq.~(S37). Figure~\ref{fig:P_cav}A shows the reconstructed pressures for the four PDMS formulations. The mean values for 10:1 and 12:1 PDMS are $-0.98$ and $-0.29~\mathrm{MPa}$, respectively. Considerably larger negative pressures are obtained for 17.5:1 and 25:1 PDMS, with mean values of $-120.3$ and $-114.9~\mathrm{MPa}$. The inferred cavitation pressure therefore varies
by more than two orders of magnitude among the investigated formulations.

The large negative pressures reconstructed for the more compliant formulations are accompanied by substantial experimental variability. As the inclusion contracts to a small fraction of its initial size, the inferred pressure becomes highly sensitive to the measured critical radius. In addition, surface creasing and nonspherical cavity introduce geometric uncertainties into the reconstruction based on spherical deformation. The estimates for the 17.5:1 and 25:1 PDMS should therefore be treated with particular caution. They represent pressures inferred from the equilibrium mechanical model rather than direct measurements of liquid tension.

Figure~\ref{fig:P_cav}B compares the reconstructed cavitation pressures with previous measurements of the critical negative pressures for water and the theoretical limits \cite{magaletti2021water,zheng1991liquids, herbert2006cavitation}. The comparison includes the saturation pressure $P_{\mathrm{sat}}$, the predicted cavitation pressure, and the liquid spinodal limit $P_{\mathrm{SPL}}$. At the experimental temperature of $80\,^\circ\mathrm{C}$, the critical pressures inferred for 10:1 and 12:1 PDMS correspond to relatively modest liquid tensions. By comparison, those reconstructed for 17.5:1 and 25:1 PDMS fall within the range of much larger hydrostatic tension (negative pressure) as considered in studies of deeply metastable water. The latter comparison is necessarily less quantitative because of the large uncertainty in the reconstructed pressures.

The cavitation pressure may also depend on nucleation sites, either inside the water or at the water--PDMS interface. A comparison with homogeneous nucleation predictions or the spinodal limit alone cannot establish the nucleation mechanism. The pronounced formulation dependence observed
here may reflect differences in the attainable deformation state, interfacial conditions, or both. Resolving these contributions would require a pressure reconstruction that accounts for the nonspherical cavity geometry, particularly for the highly contracted
inclusions in 17.5:1 and 25:1 PDMS.

\subsection*{Broadband viscoelastic response from complementary EIC and oscillatory shear plate rheometry}
 
The transient cavity evolution provides information about the mechanical response of PDMS on time scales that are inaccessible to conventional oscillatory rheometry. To examine how this response relates to the material behavior at lower rates, we combine the constitutive parameters identified from EIC with independent oscillatory shear-rheometry measurements. Both experiments were performed at $80\,^\circ\mathrm{C}$.


\begin{table}[t]
\centering
\small
\setlength{\tabcolsep}{3pt}
\renewcommand{\arraystretch}{1.15}

\textbf{(a) Parameters identified from evaporation-induced cavitation}
\par\vspace{4pt}

\begin{tabular}{@{}lccccc@{}}
\toprule
& \multicolumn{3}{c}{Shear moduli (MPa)}
& \multicolumn{2}{c}{Viscosities (Pa$\cdot$s)} \\
\cmidrule(lr){2-4}\cmidrule(l){5-6}
PDMS ratio & $G_{\mathrm{rheology}}$ & $G_1$ & $G_2$
& $\mu_1$ & $\mu_2$ \\
\midrule
10:1 ($n=3$)
& $0.472\pm0.062$ & $0.18\pm0.14$ & $0.44\pm0.15$
& $2.11\pm0.20$ & $4.17\pm2.26$ \\
12:1 ($n=3$)
& $0.195\pm0.042$ & $0.18\pm0.12$ & $0.25\pm0.07$
& $1.09\pm1.12$ & $4.61\pm2.56$ \\
17.5:1 ($n=3$)
& $0.099\pm0.041$ & $4.43\pm6.53$ & $16.6\pm15.7$
& $1.33\pm1.62$ & $5.62\pm4.06$ \\
25:1 ($n=3$)
& $0.087\pm0.007$ & $14.9\pm15.0$ & $2.18\pm1.45$
& $5.58\pm5.10$ & $8.62\pm2.60$ \\
\bottomrule
\end{tabular}

\par\vspace{10pt}

\textbf{(b) Parameters identified from oscillatory shear rheometry}
\par\vspace{4pt}

\begin{tabular}{@{}lccccccc@{}}
\toprule
& \multicolumn{4}{c}{Shear moduli (MPa)}
& \multicolumn{3}{c}{Viscosities (kPa$\cdot$s)} \\
\cmidrule(lr){2-5}\cmidrule(l){6-8}
PDMS ratio & $G_{\mathrm{rheology}}$ & $G_3$ & $G_4$ & $G_5$
& $\mu_3$ & $\mu_4$ & $\mu_5$ \\
\midrule
10:1 ($n=7$)
& $0.472\pm0.062$ & $0.101\pm0.009$
& $0.051\pm0.009$ & $0.073\pm0.047$
& $0.94\pm0.10$ & $4.6\pm1.2$ & $64\pm62$ \\
12:1 ($n=7$)
& $0.195\pm0.042$ & $0.084\pm0.018$
& $0.061\pm0.031$ & $0.085\pm0.037$
& $0.89\pm0.16$ & $6.6\pm3.6$ & $81\pm43$ \\
17.5:1 ($n=5$)
& $0.099\pm0.041$ & $0.070\pm0.017$
& $0.051\pm0.016$ & $0.068\pm0.036$
& $0.80\pm0.23$ & $4.8\pm1.7$ & $65\pm39$ \\
25:1 ($n=5$)
& $0.087\pm0.007$ & $0.036\pm0.001$
& $0.011\pm0.001$ & $0.012\pm0.005$
& $0.321\pm0.008$ & $1.02\pm0.15$ & $10.1\pm3.9$ \\
\bottomrule
\end{tabular}

\caption{\textbf{Viscoelastic parameters identified from EIC
and oscillatory shear rheometry.}
The generalized Maxwell model consists of an equilibrium
elastic branch with shear modulus $G$ and five nonequilibrium
Maxwell branches $(G_i,\mu_i)$. The equilibrium modulus $G$
was determined from rheometry and held fixed during EIC fitting.}
\label{tab:fitted_params_summary}

\end{table}

\begin{figure*}[h!]
    \centering
    \includegraphics[width=0.85 \linewidth]{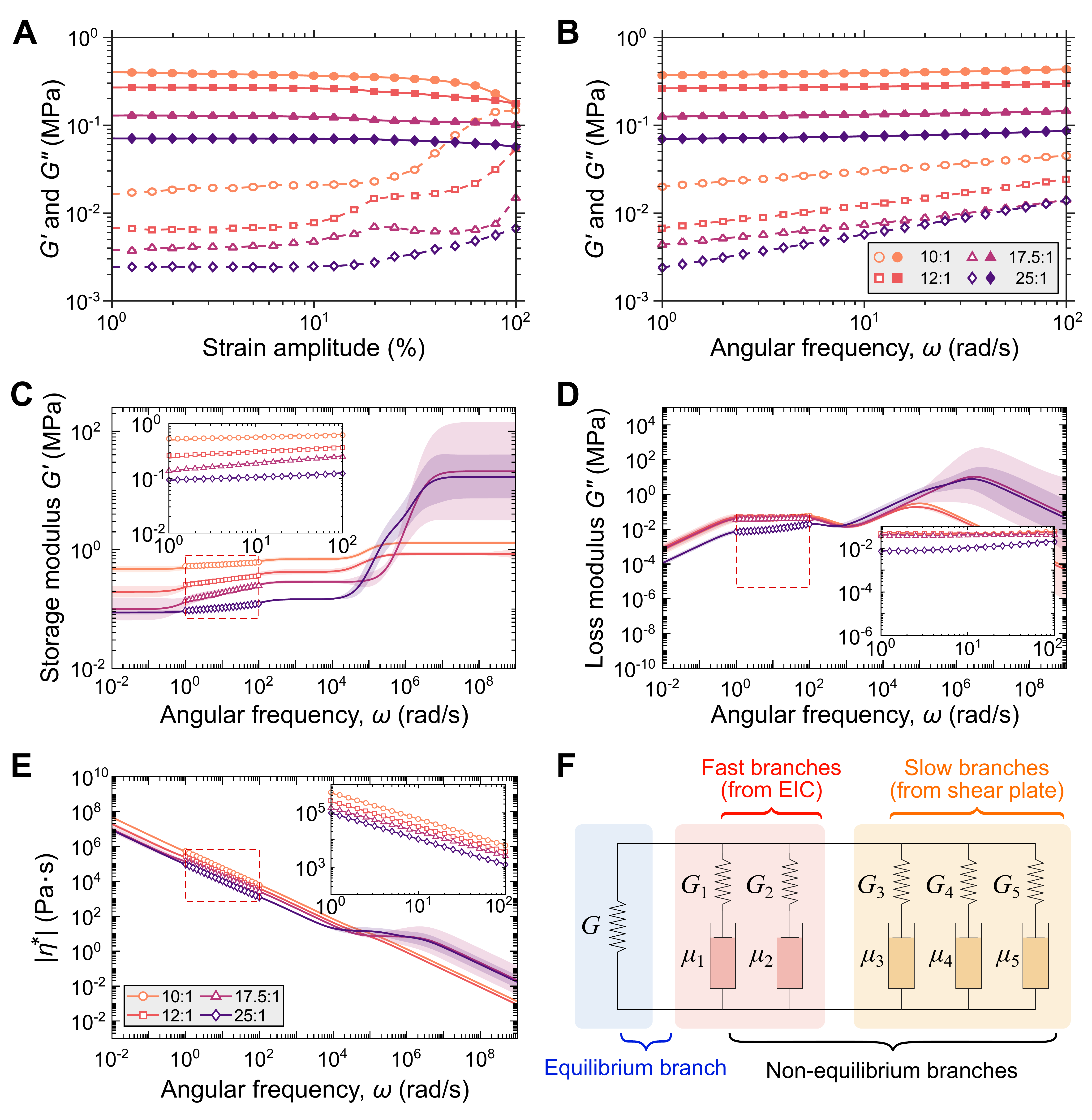}
    \caption{\small \textbf{Broadband viscoelastic response reconstructed from complementary EIC and oscillatory shear plate rheometry.}  (A) Strain-amplitude sweeps of four PDMS formulations (base-to-curing-agent ratios of 10:1, 12:1, 17.5:1, and 25:1) measured by oscillatory shear rheometry at a fixed angular frequency of 1 rad/s.
    (B) Frequency sweeps performed at a fixed shear-strain amplitude of $\gamma_0 = $ 5\% over an angular frequency range of 1–100 \(\mathrm{rad\,s^{-1}}\). All rheological measurements were conducted at \(80^\circ\mathrm{C}\). Filled and open symbols represent the storage modulus (\(G'\)) and loss modulus (\(G''\)), respectively.
    (C–E) Broadband viscoelastic response reconstructed using a generalized Maxwell model with constitutive parameters identified from complementary EIC and oscillatory shear-rheometry measurements: (C) storage modulus \(G'(\omega)\), (D) loss modulus \(G''(\omega)\), and (E) magnitude of complex viscosity \(|\eta^*(\omega)|\). The equilibrium shear modulus \(G\) was determined from shear rheometry and shared by both constitutive descriptions. Two non-equilibrium Maxwell branches (\(G_1,G_2,\mu_1,\mu_2\)) were identified from transient EIC experiments, whereas three additional branches (\(G_3\)–\(G_5\), \(\mu_3\)–\(\mu_5\)) were identified from oscillatory shear rheometry (F). Solid curves represent the combined five-branch model evaluated with the mean parameters, and shaded bands indicate \(\pm1\) standard deviation (log scale) of the combined-model response, obtained from all pairings of individual EIC events (\(n=3\)) and individually fitted rheometry specimens (\(n=7, 7, 5, 5\)). A comparison with the EIC-derived and rheometry-derived models is provided in the Supplementary Materials Fig.~S8. Symbols indicate experimental rheometry measurements, and insets highlight their experimentally accessible frequency range.}  \label{fig:results_rheometer}
\end{figure*}

Figure~\ref{fig:results_rheometer}A shows the strain-amplitude sweeps for the four PDMS formulations. A shear-strain amplitude of $\gamma_0=5\%$ was selected within the approximately linear viscoelastic regime. Frequency sweeps were subsequently performed over $1$--$100~\mathrm{rad/s}$ (Fig.~\ref{fig:results_rheometer}B). Within this frequency range, the storage modulus $G'$ exceeds the loss modulus $G''$ for the investigated formulations, consistent with their predominantly elastic response under small-amplitude oscillatory loading. Both moduli depend on PDMS formulation, with the storage modulus decreasing as the base-to-curing-agent ratio increases.

To extend the frequency range accessible through oscillatory rheometry, we additionally performed temperature-dependent frequency sweeps and constructed time--temperature superposition (TTS) master curves~\cite{ferry1980viscoelastic} referenced to $80\,^\circ\mathrm{C}$ (Supplementary Materials Fig.~S9). Measurements conducted between $-5$ and $115\,^\circ\mathrm{C}$ were shifted horizontally and vertically to obtain the reduced-frequency dependence of the storage and loss moduli. The resulting master curves extend the accessible
linear viscoelastic response to reduced angular frequencies of approximately $10^3$--$10^4~\mathrm{rad/s}$, depending on the PDMS formulation. This extension relies on time--temperature superposition rather than direct high-frequency loading at the reference temperature.

We describe the combined response using a generalized Maxwell model consisting of one equilibrium elastic branch and five non-equilibrium Maxwell branches (Fig.~\ref{fig:results_rheometer}F). The equilibrium modulus $G$ is determined from shear rheometry. The viscoelastic parameters for two branches, $(G_1,\mu_1)$ and $(G_2,\mu_2)$, are identified by fitting the transient cavity-radius histories obtained from high-rate EIC experiments. The parameters for the remaining three branches, $(G_3,\mu_3)$--$(G_5,\mu_5)$, are identified from oscillatory shear rheometry at lower rates.

The resulting constitutive parameters are summarized in Table~\ref{tab:fitted_params_summary}. Together, this approach retains a common equilibrium response while combining relaxation processes with widely different time scales extracted from two different experimental measurements.

In the small-strain limit, the generalized Maxwell model gives the frequency-dependent storage and loss moduli
\begin{align}
G'(\omega) &= G + \sum_{i=1}^{5} G_i\frac{(\omega\tau_i)^2}{1+(\omega\tau_i)^2}, \\
G''(\omega) &= \sum_{i=1}^{5} G_i\frac{\omega\tau_i}{1+(\omega\tau_i)^2},
\end{align}
where $\tau_i=\mu_i/G_i$ is the relaxation time of the $i$th Maxwell branch. The magnitude of the complex viscosity is
\begin{equation}
|\eta^*(\omega)| = \frac{\sqrt{G'(\omega)^2+G''(\omega)^2}}{\omega}.
\end{equation}

Figures~\ref{fig:results_rheometer}C--E show the broadband viscoelastic response reconstructed using the combined five-branch generalized Maxwell model. The solid curves represent predictions evaluated using the mean constitutive parameters, while the shaded bands indicate $\pm1$ standard deviation (log scale) of the predicted responses obtained from all pairwise combinations of the constitutive parameters identified from individual EIC experiments and individual oscillatory shear-rheometry measurements. The symbols represent direct measurements from oscillatory shear rheometry, whereas the high-frequency response is inferred indirectly from the measured transient cavity dynamics through constitutive identification. A comparison of the combined model with models containing only the EIC-derived or rheometry-derived relaxation branches is provided in the Supplementary Materials Section~S9 and Fig.~S8.

The TTS master curves provide an additional linear-viscoelastic reference for assessing the frequency-dependent moduli reconstructed from the combined Maxwell model (the Supplementary Materials Fig.~S9). Unlike TTS, which extends the small-amplitude oscillatory response through temperature-dependent frequency shifting, EIC directly probes transient finite-deformation behavior at the experimental temperature of $80\,^\circ\mathrm{C}$. The two approaches therefore provide complementary information about the rate-dependent response of PDMS.

The reconstructed storage modulus (Fig.~\ref{fig:results_rheometer}C) increases with frequency as successive relaxation processes become increasingly constrained by the decreasing loading time scale. In the low-frequency limit, the contribution of the non-equilibrium branches to the storage modulus vanishes, and $G'(\omega)$ approaches the equilibrium shear modulus $G$. In the high-frequency limit, the combined five-branch model predicts an instantaneous storage modulus approaching $G+\sum_{i=1}^{5}G_i$. Notably, incorporating the fast relaxation branches identified from EIC results in substantially higher predicted storage moduli at high frequencies than those obtained by extrapolating the rheometry-derived model alone. This difference is particularly pronounced for the 17.5:1 and 25:1 PDMS formulations, which exhibit lower equilibrium moduli but substantially greater predicted frequency-dependent stiffening. These results highlight the importance of characterizing short-time relaxation processes, as the high-rate stiffness of soft viscoelastic solids cannot necessarily be inferred from their low-frequency mechanical response.

The corresponding loss modulus (Fig.~\ref{fig:results_rheometer}D) reflects the contributions of the relaxation processes to energy dissipation, with each Maxwell branch contributing most strongly near its characteristic frequency, $\omega=1/\tau_i$. The rheometry-derived branches capture the dissipative response within and around the conventional measurement range, whereas the EIC-derived branches introduce additional contributions at much higher frequencies. The combined model predicts a non-monotonic frequency dependence of the loss modulus, including a pronounced high-frequency peak associated with the short relaxation times inferred from transient cavity dynamics. However, the substantial separation between the time scales accessed by rheometry and EIC leaves an intermediate frequency range that is not directly constrained by either experiment. 
Although TTS extends the linear-viscoelastic frequency range, the shortest relaxation times inferred from EIC remain largely beyond the measured TTS master curves, particularly for the more compliant PDMS formulations. The predicted decrease in the loss modulus within this frequency gap, as well as the detailed shape of the high-frequency peak, should therefore be interpreted as model-dependent features rather than independently established material behavior.

The reconstructed complex-viscosity magnitude is shown in Fig.~\ref{fig:results_rheometer}E. Its frequency dependence reflects
the combined contributions of the equilibrium elasticity and the five relaxation branches. As the storage modulus approaches its instantaneous limit and the loss modulus decreases at sufficiently high frequencies, the complex-viscosity magnitude asymptotically decreases as $1/\omega$. The broadband curves in Figs.~\ref{fig:results_rheometer}C--E are constitutive predictions based on the identified Maxwell parameters from both experiments, extending beyond the direct oscillatory measurements to much higher frequencies corresponding to the EIC.

The reconstructed high-frequency responses exhibit substantially greater variability than the low-frequency responses, particularly for the 17.5:1 and 25:1 PDMS formulations. This variability primarily arises from the constitutive parameters identified from repeated EIC experiments (Table~\ref{tab:fitted_params_summary}) and limits the quantitative resolution of individual short-time relaxation processes. Furthermore, the combined five-branch representation assumes that the relaxation processes identified independently from EIC and oscillatory shear rheometry can be incorporated into a common constitutive framework. Within these limitations, the combined measurements provide a constitutive description spanning the small-amplitude frequency response and the transient finite-deformation response generated during cavitation.

\section*{Discussion}

Evaporation-induced cavitation provides a loading pathway in which the mechanical time scale changes abruptly without an externally imposed dynamic force. The water inclusion contracts gradually through diffusion, allowing the surrounding PDMS to approach mechanical equilibrium before cavitation. Once vapor nucleation occurs, the accumulated deformation drives rapid cavity motion, and the material responds on time scales comparable to or shorter than its viscoelastic relaxation times. Unlike laser- or ultrasound-induced cavitation, where the transient response is initiated by externally deposited optical or acoustic energy, the rapid deformation in EIC originates from the instability of a slowly evolving liquid--solid system. This distinction is useful for constitutive characterization because the initial mechanical state can be estimated from the preceding quasi-static deformation, while the subsequent cavity motion provides information about the transient
response of the same material.

The transient cavity dynamics also illustrate the importance of accounting for the full viscoelastic response rather than assigning a single effective modulus or viscosity to the surrounding solid. The initial expansion is influenced by the driving pressure, cavity geometry, and elastic resistance, whereas the subsequent oscillations and their decay are sensitive to material inertia and
time-dependent stresses. In the present experiments, the pronounced oscillations observed in 10:1 PDMS and the strongly damped response in 17.5:1 PDMS provide different constraints on these competing mechanisms. The influence of constitutive model selection is illustrated in the Supplementary Materials Fig.~S7, where predictions from a neo-Hookean Kelvin--Voigt model and a generalized Maxwell model are compared with the measured transient cavity dynamics. Although both models reproduce the initial expansion, the generalized Maxwell model more closely captures the subsequent oscillations and their decay. Different combinations of constitutive parameters, and potentially different constitutive models, may produce similar transient trajectories. The inferred relaxation processes should therefore be interpreted within the assumptions of the selected model.

The combination of EIC and oscillatory shear rheometry addresses a limitation of either measurement used alone.  Oscillatory shear rheometry and EIC probe different aspects of the viscoelastic response. Conventional rheometry directly measures small-amplitude storage and loss moduli over a limited frequency range, which can be extended using time--temperature superposition when the underlying assumptions are satisfied. However, the resulting master curves describe the linear viscoelastic response and do not directly establish the material behavior under the large, rapidly evolving deformations generated
during cavitation. EIC provides a complementary transient loading condition, although its inverse
interpretation requires a constitutive model and assumptions about cavity pressure and geometry. Conversely, EIC is sensitive to the mechanical resistance activated during transient loading, but its inverse interpretation requires a constitutive description and knowledge of the initial and driving conditions. By constraining a common generalized Maxwell model with both measurements, we obtain a frequency-dependent description containing relaxation processes associated with different characteristic time scales. The predicted increase in storage modulus at high frequencies reflects the progressive suppression of viscoelastic relaxation as the loading period decreases. Similarly, the high-frequency contributions to the loss modulus arise from relaxation branches identified using the transient cavitation data. These broadband spectra are model-based reconstructions rather than direct high-frequency oscillatory measurements. In particular, the large variability of some EIC-derived parameters limits the precision with which individual high-frequency relaxation processes can be resolved.

An additional consideration is the compatibility of constitutive parameters identified from different experiments. In the present framework, the equilibrium modulus is shared, while separate Maxwell branches are identified from transient cavitation and oscillatory rheometry. Their combination assumes that the same constitutive representation remains applicable across the different deformation histories and time scales. Because all relaxation branches contribute to the stress according to their evolving internal states,
combining independently identified branches does not automatically ensure that the resulting model reproduces the original transient cavity trajectories. Forward simulations using the complete constitutive model, together with independent high-frequency measurements, would provide further tests of the reconstructed viscoelastic response. Such comparisons would also help assess the sensitivity of the inferred relaxation spectrum to the number of Maxwell branches and the constitutive model form.

The interpretation of cavitation pressure introduces a separate limitation. The critical pressure is inferred from the deformation of the surrounding solid rather than measured directly within the liquid. For the more compliant PDMS formulations, severe inclusion contraction and surface creasing produce substantial departures from spherical symmetry, making the inferred pressure particularly sensitive to geometric and constitutive assumptions. Furthermore, the cavitation threshold may depend on heterogeneous nucleation sites at the water--PDMS interface, independently of the mechanical response of the surrounding solid. The reconstructed pressures therefore characterize the critical states within the adopted mechanical model but do not establish a unique nucleation mechanism. Extending the framework to nonspherical cavity deformation and incorporating more detailed interfacial physics would improve the interpretation of cavitation onset, particularly at large contractions.

The present experiments establish the feasibility of using spontaneous cavitation to interrogate transient finite-deformation mechanics in PDMS. Extending the approach to other soft solids will require consideration of additional material processes, including nonlinear elasticity, poroelasticity, anisotropy, and damage, depending on the material system. The broader opportunity lies in using an instability that develops under slow loading to generate a transient mechanical response whose evolution is governed by material
relaxation. Combined with suitable constitutive models and complementary measurements, EIC offers an alternative route to studying mechanical behavior over time scales that are difficult to access using conventional testing alone.

\section*{Materials and Methods}

\subsection*{PDMS specimen preparation}
Polydimethylsiloxane (PDMS; Sylgard 184, Dow Corning) was prepared at base-to-curing-agent mass ratios of 10:1, 12:1, 17.5:1, and 25:1 \cite{milner2017creasing,bruning2019turning,varner2024explaining}. The base and curing agent were mixed manually for 2~min and degassed under a vacuum of approximately 25~inHg for 40~min to remove entrained air. Mixing and degassing were performed at room temperature (approximately $22\,^\circ\mathrm{C}$).
Separate specimens were prepared for oscillatory shear plate rheometry and evaporation-induced cavitation (EIC). For oscillatory shear plate rheometry, the degassed mixture was cast into 1-mm-thick sheet molds fabricated by stereolithography (Formlabs, Elastic 50A resin), cured at $60\,^\circ\mathrm{C}$ for 60~min, and punched into 8-mm-diameter disks. For EIC, the mixture was cast into polypropylene containers measuring $25\times13\times10~\mathrm{mm}^3$. After approximately 7~min of partial curing at $60\,^\circ\mathrm{C}$, a deionized-water droplet ($0.5$--$2~\upmu\mathrm{L}$) was introduced near the specimen midplane using a micropipette. The specimens were returned to the oven to complete a total curing time of 60~min. The preparation procedures for EIC and oscillatory shear plate rheometry specimens are illustrated in the Supplementary Materials Fig.~S1.

\subsection*{Oscillatory shear plate rheometry}
Oscillatory measurements were performed using a rotational rheometer (ARES-G2, TA Instruments) with an 8-mm-diameter stainless-steel parallel-plate geometry. Each PDMS disk was centered between the plates, and a nominal gap of 1~mm was established under a normal preload of 100--200~mN. Measurements were conducted at $80\,^\circ\mathrm{C}$, matching the nominal EIC temperature. Before data acquisition, specimens were allowed to equilibrate for 300~s and held isothermally for an additional 60~s.
Strain-amplitude sweeps were performed at $\omega=1~\mathrm{rad}\,\cdot\,\mathrm{s^{-1}}$ by varying the shear-strain amplitude logarithmically from 1\% to 100\% to identify the approximately linear viscoelastic regime. Frequency sweeps were then conducted at a fixed shear-strain amplitude of $\gamma_0=5\%$, with $\omega$ varied logarithmically from 1 to $100~\mathrm{rad\,s^{-1}}$. The storage modulus $G'$, loss modulus $G''$, and loss tangent $\tan\delta$ were recorded.

Additional temperature-dependent frequency sweeps were performed between $-5$ and $115\,^\circ\mathrm{C}$ at an oscillatory shear-strain amplitude of approximately $5\%$ and angular frequencies of approximately $1$--$40~\mathrm{rad/s}$. Time--temperature superposition master curves were constructed using $80\,^\circ\mathrm{C}$ as the reference temperature. Horizontal shift factors $a_T$ were determined from the storage-modulus data and applied consistently to the loss-modulus data. Vertical shift factors $b_T$ were also introduced to account for temperature-dependent changes in modulus. The resulting master curves and shift factors are presented in the Supplementary Materials Fig.~S9.

\subsection*{Evaporation-induced cavitation experiment}
PDMS specimens containing a single water inclusion were placed between two planar heaters inside a transparent polycarbonate chamber (Fig.~\ref{fig:img_seq_sph}A). The heaters contacted the upper and lower specimen surfaces and were operated through a solid-state relay controlled by a proportional--integral--derivative (PID) controller. A type-K thermocouple was embedded in the PDMS at the depth of the water inclusion, laterally offset from the specimen centerline to avoid disturbing the inclusion. The controller setpoint was $80\,^\circ\mathrm{C}$; the measured temperature near the inclusion was maintained within $\pm5\,^\circ\mathrm{C}$ during each experiment. This tolerance refers to the local thermocouple reading, not to the temperature uniformity throughout the specimen. The temperature near the inclusion was monitored throughout each experiment, whereas the humidity inside the chamber was neither controlled nor measured.

Inclusion shrinkage before cavitation was recorded at one frame per minute using a USB camera (PixeLINK, Ottawa, Canada) fitted with a Nikon NIKKOR 50-mm f/1.4 lens, extension tubes, and a C-mount adapter. The transient response after nucleation was recorded at 100,000 frames/s using a high-speed camera (i-SPEED 514, Olympus IMS Technologies, UK) fitted with a Nikon NIKKOR 85-mm f/2 lens and 68~mm of Meike N-AF extension tubes. High-speed imaging was performed under LED illumination. Triggered acquisition was initiated by the abrupt change in image intensity associated with vapor-cavity formation. The two cameras provided orthogonal views of the specimen for tracking the inclusion during the slow and transient stages.

The inclusion boundary was extracted from the image sequences using Canny edge detection. A circular fit based on the Taubin method was used to obtain an effective radius $R(t)$ \cite{taubin1991estimation,IMRFit2026wang}. For inclusions that developed creases or other nonspherical deformations, this fitted radius was retained as a geometric descriptor for comparison with the spherically symmetric model. The critical radius $R_c$ was determined from the final pre-cavitation configuration. The onset of surface creasing was identified separately from the cavitation event.

\section*{Author Contributions}

J.K. and J.Y. performed experiments, developed
the theoretical analysis, processed data, and
drafted the manuscript. J.Y. supervised J.K.;
R.H. co-mentored J.K. and helped develop and
validate the theoretical analysis.
R.H., J.G., and K.R.-C. reviewed and
edited the manuscript.

\section*{Data Availability}
The experimental cavity-radius histories, oscillatory shear-rheometry data, and computational codes used for cavity-dynamics simulations and constitutive parameter identification will be made publicly available in a repository upon publication.

\section*{Acknowledgments}
J.Y. gratefully acknowledges funding support from the U.S. National Science Foundation (NSF) under Grant No. CMMI 2441460. J.Y. acknowledges the U.S. Office of Naval Research under Grant No. N000142612190 through Dr. Timothy Bentley. 


\bibliographystyle{unsrtnat}
\bibliography{reference}

\end{document}


\maketitle

\begin{center}
\small
$^{1}$Department of Aerospace Engineering and
Engineering Mechanics,
The University of Texas at Austin,
Austin, TX 78712, USA

\vspace{3pt}

$^{2}$Texas Materials Institute,
The University of Texas at Austin,
Austin, TX 78712, USA

\vspace{3pt}

$^*$Corresponding author:
jin.yang@austin.utexas.edu
\end{center}

\section{PDMS specimen preparation}
\label{sec:SI_fabrication}

\begin{figure}[h!]
    \centering
    \includegraphics[width=1\linewidth]{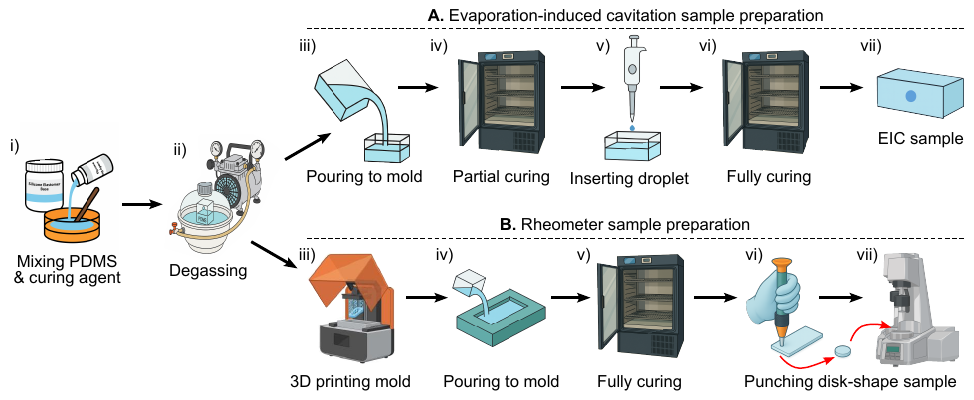}
    \caption{\small \textbf{PDMS specimen preparation.} (A) EIC specimens were prepared by mixing and degassing Sylgard 184 PDMS, casting into a container, partial curing, introducing a water inclusion, and completing the cure.
(B) Rheometry specimens were prepared by casting degassed PDMS into a sheet
mold, curing the sheet, and punching disk-shaped specimens.}
    \label{fig:pdms_preparation_workflow}
\end{figure}

Figure~\ref{fig:pdms_preparation_workflow} summarizes the distinct preparation
procedures used for evaporation-induced cavitation (EIC) and oscillatory shear
rheometry. Sylgard 184 PDMS was mixed at base-to-curing-agent mass ratios of
10:1, 12:1, 17.5:1, and 25:1. The mixtures were degassed before casting.
For EIC specimens, PDMS was partially cured before a deionized-water droplet
was introduced into the specimen; curing was then completed with the inclusion
embedded in the polymer. For rheometry, PDMS was cast into sheets, fully
cured, and punched into circular specimens. The exact mixing, curing,
specimen dimensions, and temperature-control procedures are reported in
Materials and Methods of the main text.

\section{Theoretical framework}
\subsection{Kinematics }
\label{sec:kinematics}
We model the inclusion as a spherical cavity embedded in an incompressible solid undergoing spherically symmetric deformation \cite{guo2023crack,wang2023osmotic}. Let $r_0$ and $r(r_0,t)$ denote the radial coordinates of a material point in the reference and current configurations, respectively, and let $R(t)$ be the cavity radius (main manuscript Fig.~1B). Conservation of material volume gives
\begin{equation}
    r(r_0,t)=\left[r_0^3-R_{\mathrm{eq}}^3+R^3(t)\right]^{1/3},
    \label{eq:radius equation}
\end{equation}
where $R_{\mathrm{eq}}$ is the reference equilibrium radius for the stage being modeled. The deformation gradient is
\begin{equation}
    \mathbf F=\operatorname{diag}\!\left(\frac{\partial r}{\partial r_0},\frac{r}{r_0},\frac{r}{r_0}\right),
\end{equation}
and the circumferential stretch is $\lambda=r/r_0$. The incompressibility constraint is
\begin{equation}
    \det\mathbf F=\frac{\partial r}{\partial r_0}\left(\frac{r}{r_0}\right)^2=1.
\end{equation}
Differentiating \eqref{eq:radius equation} at fixed $r_0$ gives the radial velocity
\begin{equation}
    v_r(r_0,t)=\frac{\partial r}{\partial t}=\frac{R^2\dot R}{r^2},
\end{equation}
where a dot denotes differentiation with respect to time. The corresponding radial acceleration is
\begin{equation}
    a_r(r,t)=\frac{R^2\ddot R+2R\dot R^2}{r^2}-\frac{2R^4\dot R^2}{r^5}.
    \label{eq:radial-acceleration}
\end{equation}

The rate-of-deformation tensor is the symmetric part of the spatial velocity
gradient,
\begin{equation}
 \mathbf D=\tfrac12\bigl(\nabla\mathbf v+(\nabla\mathbf v)^{\mathsf T}\bigr).
 \label{eq:SI_D_definition}
\end{equation}
For purely radial motion, the nonzero components in an orthonormal spherical
basis are
\begin{equation}
 D_{rr}=\frac{\partial v_r}{\partial r},\qquad
 D_{\theta\theta}=D_{\phi\phi}=\frac{v_r}{r},
\end{equation}
which reduce to
\begin{equation}
 D_{rr}=-2\frac{R^2\dot R}{r^3},\qquad
 D_{\theta\theta}=D_{\phi\phi}=\frac{R^2\dot R}{r^3}.
 \label{eq:SI_D_components}
\end{equation}
Consequently, $\mathrm{tr}\,\mathbf D=0$, consistent with incompressibility.
The radial component has the opposite sign to the circumferential components:
radial expansion stretches the solid circumferentially and compresses it
radially, whereas inclusion contraction reverses these signs.

We define the equivalent strain rate using the second invariant of
$\mathbf D$,
\begin{equation}
 \dot\varepsilon_{\mathrm{eq}}=\sqrt{\frac{2}{3}\mathbf D:\mathbf D}.
 \label{eq:SI_eps_definition}
\end{equation}
With \eqref{eq:SI_D_components},
\begin{equation}
 \mathbf D:\mathbf D
 =6\left(\frac{R^2\dot R}{r^3}\right)^2,
\end{equation}
and therefore
\begin{equation}
 \dot\varepsilon_{\mathrm{eq}}(r,t)
 =2\frac{R^2(t)|\dot R(t)|}{r^3}.
 \label{eq:SI_eps_spatial}
\end{equation}
This quantity decreases as $r^{-3}$ away from the cavity. Its maximum value
within the surrounding solid is attained at the material boundary,
\begin{equation}
 \dot\varepsilon_{\mathrm{eq}}^{\mathrm{EIC}}(t)
 =2\left|\frac{\dot R(t)}{R(t)}\right|.
 \label{eq:SI_eps_wall}
\end{equation}
The absolute value makes this scalar nonnegative in both contraction and
expansion. Here $\dot\varepsilon_{\mathrm{eq}}$ denotes a rate-of-deformation
invariant, not the time derivative of a separately defined finite-strain
measure. The spherical approximation becomes less accurate once the
inclusion develops deep surface creases or other nonspherical shapes; the
reported value is then an effective boundary strain-rate estimate.


\subsection{Finite-deformation viscoelastic constitutive model}
The surrounding PDMS matrix is represented by a generalized finite-deformation Zener model with one equilibrium elastic branch in parallel with $N$ non-equilibrium Maxwell branches \cite{bergstrom1998constitutive,reese1998theory} (Fig.~1B). The total Cauchy stress is
\begin{equation}
    \boldsymbol\sigma=\boldsymbol\sigma^{\mathrm{eq}}+
    \sum_{n=1}^{N}\boldsymbol\sigma_n^{\mathrm{neq}}.
\end{equation}
The equilibrium branch describes the relaxed elastic response; the Maxwell branches account for stresses that evolve and relax over finite time scales.

The equilibrium branch is modeled as an incompressible neo-Hookean solid with strain-energy density
\begin{equation}
    W=\frac{G}{2}(I_1-3),
    \label{eq:strain energy density}
\end{equation}
where $G$ is the equilibrium shear modulus, $I_1=\operatorname{tr}(\mathbf B)$, and $\mathbf B=\mathbf F\mathbf F^{\top}$. Its Cauchy stress is
\begin{equation}
    \boldsymbol\sigma^{\mathrm{eq}}=G\mathbf B-p^{\mathrm{eq}}\mathbf I,
\end{equation}
where $p^{\mathrm{eq}}$ is the pressure-like term associated with incompressibility.

Each non-equilibrium branch contains a Hencky elastic spring in series with a viscous dashpot \cite{toyjanova20143d,estrada2018high,tzoumaka2023modeling}. The deformation gradient is decomposed multiplicatively as
\begin{equation}
    \mathbf F=\mathbf F_n^e\mathbf F_n^v,
\end{equation}
with $\mathbf F_n^e$ and $\mathbf F_n^v$ denoting the elastic and viscous parts. The branch free-energy density and elastic Hencky strain are
\begin{equation}
    \psi_n^{\mathrm{neq}}=G_n\left\|\operatorname{dev}\mathbf E_n^e\right\|^2,
    \qquad
    \mathbf E_n^e=\frac{1}{2}\ln\!\left[(\mathbf F_n^e)^{\top}\mathbf F_n^e\right],
    \label{eq: Psi_Hencky}
\end{equation}
where $G_n$ is the branch shear modulus. For incompressible elastic deformation, $\operatorname{tr}\mathbf E_n^e=0$, and the elastic Mandel stress takes the form
\begin{equation}
    \mathbf M_n^e=2G_n\mathbf E_n^e-p_n^{\mathrm{neq}}\mathbf I.
\end{equation}

Under spherical symmetry, the circumferential stretch satisfies $\lambda=\lambda_n^e\lambda_n^v$, and the branch deviatoric-stress components become
\begin{equation}
    s_{n,rr}^{\mathrm{neq}}=-4G_n\ln\lambda_n^e,
    \qquad
    s_{n,\theta\theta}^{\mathrm{neq}}=s_{n,\phi\phi}^{\mathrm{neq}}=2G_n\ln\lambda_n^e.
\end{equation}

The rate of viscous deformation is related to the Mandel stress \cite{tzoumaka2023modeling}
\begin{equation}
    \operatorname{dev}\mathbf M_n^e=2\mu_n\mathbf D_n^v,
    \qquad
    \mathbf D_n^v=\operatorname{sym}\!\left[\dot{\mathbf F}_n^v(\mathbf F_n^v)^{-1}\right],
    \label{eq:linear viscosity}
\end{equation}
where $\mu_n$ denotes the viscosity of the $n$th dashpot. 

For spherical deformation, we obtain
\begin{equation}
    \frac{\dot\lambda}{\lambda}-\frac{\dot\lambda_n^e}{\lambda_n^e}
    =\frac{G_n}{\mu_n}\ln\lambda_n^e,
    \label{eq:get rid of lambda_v}
\end{equation}
which yields the evolution equation for the stress in each non-equilibrium branch
\begin{equation}
    \tau_n\dot s_{n,rr}^{\mathrm{neq}}+s_{n,rr}^{\mathrm{neq}}
    =-4\mu_n\frac{\dot\lambda}{\lambda},
    \qquad \tau_n=\frac{\mu_n}{G_n}.
    \label{eq:s_noneq_diff}
\end{equation}
The branch stress relaxes when the loading time greatly exceeds $\tau_n$ and contributes to the transient resistance when deformation occurs on a comparable or shorter time scale.

The thermodynamic consistency of the adopted constitutive model is established by showing that each Maxwell branch satisfies the nonnegative dissipation requirement. For non-equilibrium branch $n$, we adopt the multiplicative kinematics $\mathbf F=\mathbf F_n^e\mathbf F_n^v$, with elastic Hencky strain
$\mathbf E_n^e$ and elastic Mandel stress $\mathbf M_n^e$. The Newtonian dashpot obeys
\begin{equation}
 \operatorname{dev}\mathbf M_n^e
 =2\mu_n\mathbf D_n^v,\qquad
 \mathbf D_n^v=\operatorname{sym}
 \bigl(\dot{\mathbf F}_n^v(\mathbf F_n^v)^{-1}\bigr).
 \label{eq:SI_dashpot}
\end{equation}
Incompressible viscous flow implies
$\operatorname{tr}\mathbf D_n^v=0$. The internal dissipation of branch $n$
is therefore
\begin{equation}
 \begin{aligned}
 \mathcal D_n
 &=\mathbf M_n^e:\mathbf D_n^v\\
 &=\operatorname{dev}\mathbf M_n^e:\mathbf D_n^v\\
 &=\frac{1}{2\mu_n}
 \bigl\|\operatorname{dev}\mathbf M_n^e\bigr\|^2\ge0
 \qquad(\mu_n>0).
 \end{aligned}
 \label{eq:SI_dissipation}
\end{equation}
The total dissipation is the sum over all Maxwell branches,
$\mathcal D=\sum_n\mathcal D_n\ge0$.
This establishes nonnegative viscous dissipation for the viscoelastic model; it does not remove uncertainties associated with constitutive-model
selection or inverse parameter identification.

\subsection{Momentum balance and boundary conditions}
The surrounding solid satisfies the spatial momentum balance
\begin{equation}
    \nabla\cdot\boldsymbol\sigma=\rho\mathbf a,
    \label{eq:cauchy-momentum}
\end{equation}
where $\rho$ is the PDMS density. Under spherical symmetry, the radial component is
\begin{equation}
    \frac{\partial\sigma_{rr}}{\partial r}
    +\frac{2}{r}(\sigma_{rr}-\sigma_{\theta\theta})
    =\rho a_r.
    \label{eq:momentum_eq_r}
\end{equation}
The boundary conditions are
\begin{align}
    \sigma_{rr}(R,t)&=-p_b(t)+\frac{2\gamma}{R},
    \label{eq:BC_bubble wall}\\
    \sigma_{rr}(r\rightarrow\infty,t)&=-p_\infty,
    \label{eq:BC_far field}
\end{align}
where $p_b$ is the inclusion or cavity pressure, $\gamma$ is the interfacial tension, and $p_\infty$ is the far-field pressure.

Integrating the radial momentum balance from the cavity wall to the far field gives the Rayleigh--Plesset-type equation
\begin{equation}
    R\ddot R+\frac{3}{2}\dot R^2
    =\frac{1}{\rho}\left(p_b-p_\infty+S-\frac{2\gamma}{R}\right),
    \label{eq:RP}
\end{equation}
where the contribution of the solid is
\begin{equation}
    S=S^{\mathrm{eq}}+\sum_{n=1}^{N}S_n^{\mathrm{neq}},
    \label{eq:S}
\end{equation}
with
\begin{align}
    S^{\mathrm{eq}}
    &=\int_R^\infty\frac{2}{r}\left(s_{rr}^{\mathrm{eq}}-s_{\theta\theta}^{\mathrm{eq}}\right)\,\mathrm dr, 
    \label{eq:S_eq}\\
    S_n^{\mathrm{neq}}
    &=\int_R^\infty\frac{2}{r}\left(s_{n,rr}^{\mathrm{neq}}-s_{n,\theta\theta}^{\mathrm{neq}}\right)\,\mathrm dr.
    \label{eq:S_neq}
\end{align}
The non-equilibrium stress fields are computed by integrating \eqref{eq:s_noneq_diff} and evaluating the corresponding radial integrals. We use an incompressible-matrix, low-Mach-number approximation and neglect compressibility corrections of the Keller--Miksis or Gilmore type \cite{keller1980bubble,gilmore1952growth,yang2021predicting}. The nondimensional governing equations and associated dimensionless groups are provided in SI Appendix, Section~S3 and Table~S1.

\subsection{Slow diffusion-controlled loading and cavitation pressure}
\label{sec:theory_slow_regime}
Before cavitation, water diffuses from the inclusion into the PDMS and subsequently escapes to the surroundings by evaporation \cite{harley2012thermodynamic,cai2010osmotic,wang2023osmotic}. Under spherical symmetry, 
a quasi-steady diffusion model \cite{milner2017creasing,bruning2019turning} predicts the inclusion radius as a function of time \cite{rice2006dissolution}
\begin{equation}
    R(t)=R_{\mathrm{eq}}
    \left(1-\frac{2S_fD_{w}t}{R_{\mathrm{eq}}^2}\right)^{1/2},
    \label{eq: diffusion R-t}
\end{equation}
where $D_{w}$ is the diffusivity of water in PDMS, $R_{\mathrm{eq}}$ denotes the initial inclusion radius for the slow stage, and
\begin{equation}
    S_f=\frac{C^*-C_0}{\rho_w(1-C^*/\rho)}
\end{equation}
is the solubility factor. Here, $C^*$ denotes the equilibrium water concentration in PDMS at the liquid--solid interface, and $C_0$ denotes the far-field water concentration in PDMS, which depends on the temperature and humidity of the surrounding environment.  The quantities $\rho_w$ and $\rho$ are the densities of water and PDMS, respectively. Following Milner et al.~\cite{milner2017creasing}, we adopt $C_0/\rho=2.6\times10^{-5}$, $C^*/\rho=7.5\times10^{-4}$, and $\rho=965~\mathrm{kg\,m^{-3}}$, giving $S_f=7.0\times10^{-4}$. Equation~(\ref{eq: diffusion R-t}) can be rearranged as
\begin{equation}
    1-\left(\frac{R}{R_{\mathrm{eq}}}\right)^2
    =\frac{2S_fD_{w}}{R_{\mathrm{eq}}^2}\,t,
\end{equation}
which determines $D_{w}$ from a linear fit to the measured radius history.

For the measured slow-stage velocities, approximately $(2$--$3)\times10^{-8}~\mathrm{m\,s^{-1}}$ on average, the inertial terms in \eqref{eq:RP} are negligible compared with the pressure and elastic terms. The loading duration is also long relative to the Maxwell relaxation times, so $S_n^{\mathrm{neq}}\simeq0$ and $S\simeq S^{\mathrm{eq}}$. The quasi-static inclusion pressure is therefore
\begin{equation}
    p_b\simeq p_\infty+\frac{2\gamma}{R}
    +\frac{G}{2}\left[5-\left(\frac{R_{\mathrm{eq}}}{R}\right)^4
    -4\frac{R_{\mathrm{eq}}}{R}\right].
    \label{eq:pb_slow}
\end{equation}
At the measured critical radius $R_c$, the corresponding cavitation pressure is
\begin{equation}
    p_{\mathrm{cav}}=p_\infty+\frac{2\gamma}{R_c}
    +\frac{G}{2}\left[5-\left(\frac{R_{\mathrm{eq}}}{R_c}\right)^4
    -4\frac{R_{\mathrm{eq}}}{R_c}\right].
    \label{eq:p_cav}
\end{equation}
The time required to reach this critical radius follows from \eqref{eq: diffusion R-t}:
\begin{equation}
    t_{\mathrm{slow}}=\frac{R_{\mathrm{eq}}^2}{2D_{w}S_f}
    \left[1-\left(\frac{R_c}{R_{\mathrm{eq}}}\right)^2\right].
    \label{eq:t_slow}
\end{equation}

The corresponding critical circumferential stretch is $\lambda_c=R_c/R_{\mathrm{eq}}$; the stretch at the onset of visible surface creasing is denoted by $\lambda_{\mathrm{crease}}$. For creased inclusions, both quantities are based on the fitted effective radius rather than a fully resolved three-dimensional cavity geometry.

\subsection{Transient inertial cavitation}
\label{Sec:model_fast}
We set $t'=0$ at the onset of spontaneous cavitation and prescribe the initial conditions
\begin{equation}
    R(0)=R_c^f,\qquad \dot R(0)=U_0,
\end{equation}
where $R_c^f$ is the initial cavity radius measured using the high-speed camera, and $U_0$ is estimated from the early-time cavity-radius history. Upon vapor nucleation, the release of hydrostatic tension within the liquid drives rapid cavity expansion, generating inertial motion and non-equilibrium viscoelastic stresses in the surrounding PDMS. The post-cavitation equilibrium radius $R_{\mathrm{eq}}^f$ is determined independently from the transient cavity-radius measurements and is distinguished from the initial inclusion radius $R_{\mathrm{eq}}^s$ measured during the slow stage.

Over the characteristic time scale of transient cavity expansion ($\sim 10^{-4}$~s), water transport between the cavity and the surrounding PDMS is assumed to be negligible. The total mass of water remaining in the cavity is therefore approximately conserved, although mass exchange between the liquid and vapor phases may occur within the cavity. Because the density of water vapor is substantially lower than that of liquid water, appreciable cavity expansion can occur through vaporization of only a small fraction of the remaining liquid.

In the present model, rather than explicitly resolving liquid--vapor phase transitions and heat transfer, we adopt an effective isothermal pressure--volume relation to close the transient cavity-dynamics equations:
\begin{equation}
    p_b(t')R^3(t') = p_b(\infty)(R_{\mathrm{eq}}^f)^3.
\end{equation}
Taking the post-cavitation equilibrium configuration as the elastic reference configuration in the transient model gives
\begin{equation}
    p_b(\infty)=p_\infty+\frac{2\gamma}{R_{\mathrm{eq}}^f}.
\end{equation}
The effective initial cavity pressure immediately after nucleation is then
\begin{equation}
    p_b(0)=\left(p_\infty+\frac{2\gamma}{R_{\mathrm{eq}}^f}\right)
\left(\frac{R_{\mathrm{eq}}^f}{R_c^f}\right)^3.
\end{equation}

The transient cavity-radius history is obtained by solving \eqref{eq:RP} together with the viscoelastic branch evolution equations and the prescribed initial and boundary conditions. The adopted pressure--volume relation is a phenomenological approximation and does not imply complete vaporization of the remaining liquid. In particular, it does not explicitly account for the saturation vapor pressure, vaporization and condensation kinetics, or the potential contribution of noncondensable gases. These approximations may introduce uncertainty into the reconstructed cavity pressure and, consequently, the inferred viscoelastic parameters.

\section{Nondimensional governing equations and time scales}
\label{sec:SI_nondim}

For the spherical Rayleigh--Plesset-type model described in Materials and
Methods, we select the reference radius $R^f_{\mathrm{eq}}$ (equilibrium radius  during the fast stage), the pressure
$p_\infty$, and the velocity $v_c=\sqrt{p_\infty/\rho}$ as characteristic
scales. The corresponding time scale is $t_c=R_{\mathrm{eq}}/v_c$. Stars denote
dimensionless variables, with $R^*=R/R_{\mathrm{eq}}$,
$t^*=t/t_c$, $\dot R^*=\dot R/v_c$, and $p^*=p/p_\infty$.
The group definitions are collected in Table~\ref{tab:nondim}.

\begin{table}[htbp]
\centering
\caption{\textbf{Dimensionless variables and groups.} All length-dependent
groups use the same reference radius $R_{\mathrm{eq}}$.}
\label{tab:nondim}
\small
\begin{tabular}{@{}ll@{}}
\toprule
\textbf{Quantity} & \textbf{Definition} \\
\midrule
Reference velocity & $v_c=\sqrt{p_\infty/\rho}$ \\
Reference time & $t_c=R^f_{\mathrm{eq}}/v_c$ \\
Radius and time & $R^*=R/R^f_{\mathrm{eq}}$, \quad $t^*=t/t_c$ \\
Wall velocity & $\dot R^*=\dot R/v_c$ \\
Pressure and solid resistance & $p_b^*=p_b/p_\infty$, \quad $S^*=S/p_\infty$ \\
Weber number & $\mathrm{We}=p_\infty R^f_{\mathrm{eq}}/(2\gamma)$ \\
Cauchy number & $\mathrm{Ca}=p_\infty/G$ \\
Branch Reynolds number & $\mathrm{Re}_n=\rho v_c R^f_{\mathrm{eq}}/\mu_n$ \\
Branch Deborah number & $\mathrm{De}_n=\mu_n v_c/(G_n R^f_{\mathrm{eq}})$ \\
\bottomrule
\end{tabular}
\end{table}

The dimensional cavity equation in the main text is
\begin{equation}
 R\ddot R+\frac32\dot R^2
 =\frac{1}{\rho}\left(p_b-p_\infty+S-\frac{2\gamma}{R}\right).
 \label{eq:SI_RP_dimensional}
\end{equation}
With the scales in Table~\ref{tab:nondim}, its dimensionless form is
\begin{equation}
 R^*\frac{\mathrm{d}^2R^*}{\mathrm{d}{t^*}^2}
 +\frac32\left(\frac{\mathrm{d}R^*}{\mathrm{d}t^*}\right)^2
 =p_b^*-1+S^*-\frac{1}{\mathrm{We}\,R^*}.
 \label{eq:SI_RP_dimensionless}
\end{equation}
For a neo-Hookean equilibrium branch, the dimensionless stress integral is
\begin{equation}
 S^{*,\mathrm{eq}}
 =-\frac{1}{2\mathrm{Ca}}\left[5-\frac{1}{(R^*)^4}-\frac4{R^*}\right],
 \label{eq:SI_Seq_dimensionless}
\end{equation}
while the evolution equation for non-equilibrium branch $n$ becomes
\begin{equation}
 \mathrm{De}_n\,\frac{\mathrm{d}s_{n,rr}^{*,\mathrm{neq}}}
 {\mathrm{d}t^*}+s_{n,rr}^{*,\mathrm{neq}}
 =-\frac4{\mathrm{Re}_n}\frac{1}{\lambda}
 \frac{\mathrm{d}\lambda}{\mathrm{d}t^*}.
 \label{eq:SI_branch_dimensionless}
\end{equation}
At nucleation, the normalized initial conditions are
$R^*(0)=R_c/R_{\mathrm{eq}}$ and
$(\mathrm{d}R^*/\mathrm{d}t^*)_{0}=U_0/v_c$.
Here $p_\infty$ is the positive reference pressure and $\rho$ the solid
density. The resulting equations correspond to the incompressible
Rayleigh--Plesset-type formulation retained in the present model; they do not
include the compressibility terms of the Keller--Miksis equation~\cite{Yang2024Estimating}.

\section{Processing of the experimental radius histories}
\label{sec:SI_processing}

The slow inclusion evolution was recorded at one image per minute, whereas
the post-nucleation cavity motion was recorded at 100,000 frames~s$^{-1}$.
For both stages, the outer boundary contacting PDMS was tracked to obtain
$R(t)$. Radial velocity was obtained by differentiating the measured radius
history with respect to its acquisition time. For a uniformly sampled
record, an interior centered-difference estimate has the form
\begin{equation}
 \dot R(t_i)\simeq\frac{R(t_{i+1})-R(t_{i-1})}{2\Delta t},
 \label{eq:SI_difference}
\end{equation}
where $\Delta t$ is the sampling interval. The corresponding strain-rate
history was calculated using \eqref{eq:SI_eps_wall}; the tensor
components were calculated using \eqref{eq:SI_D_components} at $r=R(t)$.
The signed derivative was determined before taking its absolute value.

The stages were analyzed separately. In the slow stage, the discontinuous
radius increase associated with cavitation was excluded from the
pre-cavitation strain-rate analysis. The fast record was restricted to the
observed inertial transient. For event $k$, the peak local rate is
\begin{equation}
 \dot\varepsilon_{\mathrm{eq,peak}}^{(k)}
 =\max_{t\in\mathcal T_k}\dot\varepsilon_{\mathrm{eq}}^{(k)}(t),
 \label{eq:SI_peak}
\end{equation}
where $\mathcal T_k$ denotes the retained time interval for that stage.
These are the maxima of individual time histories, not averages over time.
Because numerical differentiation amplifies fluctuations in measured radii,
particularly for minute-scale images with small displacements, peak rates
are sensitive to measurement noise and to the derivative-estimation procedure.

\section{Temporal sampling and fitting windows for EIC parameter identification}
\label{sec:SI_sampling}

\begin{figure}[h!]
\centering
\includegraphics[width=\linewidth]{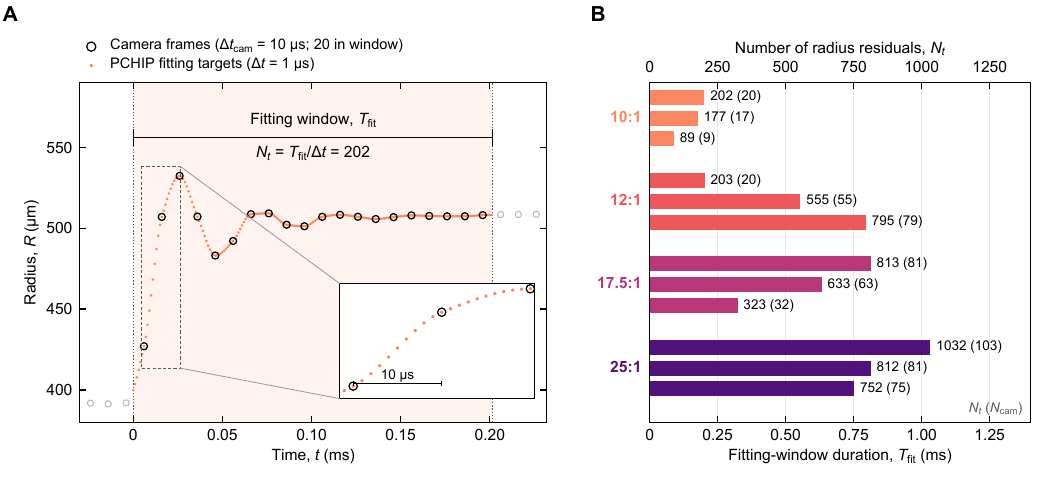}
\caption{\small \textbf{Temporal sampling and fitting windows used for EIC parameter identification.}
(A) Radius history of a representative 10:1 PDMS event. Black open circles are camera frames ($\Delta t_{\mathrm{cam}}=10\,\mu\mathrm{s}$) and colored dots are the PCHIP-interpolated fitting targets ($\Delta t=1\,\mu\mathrm{s}$) at which the residuals in Eq.~(\ref{eq: obj}) of the main text are evaluated. The shaded region marks the fitting window, $0\le t<T_{\mathrm{fit}}$, which contains $N_t=T_{\mathrm{fit}}/\Delta t=202$ residuals and 20 camera frames; gray circles are frames outside the window. The inset enlarges the dashed region to compare the two sampling intervals.
(B) Fitting-window duration $T_{\mathrm{fit}}$ (bottom axis) and the corresponding number of residuals $N_t$ (top axis) for all 12 events (three per formulation). Each bar is labeled with $N_t$ and, in parentheses, the number of camera frames within the window, $N_{\mathrm{cam}}$. Across events, $N_t=89$--$1032$ (median 594) and $N_{\mathrm{cam}}=9$--$103$. Colors denote the PDMS base-to-curing-agent ratio, as in the main text.}
\label{fig:SI_EIC_sampling}
\end{figure}

The post-nucleation radius histories were recorded at $10^5$ frames\,s$^{-1}$ ($\Delta t_{\mathrm{cam}}=10\,\mu\mathrm{s}$; Section~\ref{sec:SI_processing}). For parameter identification, each history was interpolated onto a uniform grid with $\Delta t=1\,\mu\mathrm{s}$ by piecewise cubic Hermite interpolation (PCHIP). The objective function in Eq.~(\ref{eq: obj}) of the main text was evaluated at every grid point within the fitting window $0\le t^*<t^*_{\mathrm{fit}}$, where $t^*$ is the dimensionless time defined in Section~\ref{sec:SI_nondim}, so that the window duration is $T_{\mathrm{fit}}=t^*_{\mathrm{fit}}\,t_c$. The number of residuals is therefore $N_t=T_{\mathrm{fit}}/\Delta t$ (Fig.~\ref{fig:SI_EIC_sampling}A). Because $T_{\mathrm{fit}}$ differed between events, $N_t$ ranged from 89 to 1032 across the 12 events (median 594), corresponding to 9--103 camera frames within the windows (Fig.~\ref{fig:SI_EIC_sampling}B). The interpolated points resolve the measured trajectory between frames but are not additional independent measurements.

\section{Inverse identification and broadband reconstruction}
For each EIC event, the measured $R_c$, post-cavitation $R_{\mathrm{eq}}$, and initial expansion velocity $U_0$ were prescribed in the forward model. The equilibrium modulus $G$ was determined from oscillatory shear rheometry and held fixed during the EIC inversion. The EIC-derived parameter vector was therefore
\begin{equation}
    \boldsymbol\theta_{\mathrm{EIC}}=(G_1,G_2,\mu_1,\mu_2).
\end{equation}
For each trial parameter set, the coupled cavity-dynamics and constitutive equations were integrated numerically to predict $R_{\mathrm{model}}(t_i;\boldsymbol\theta_{\mathrm{EIC}})$. The parameters were obtained by minimizing
\begin{equation}
    J(\boldsymbol\theta_{\mathrm{EIC}})
    =\sum_{i=1}^{N_t}\left[
    R_{\mathrm{exp}}(t_i)-R_{\mathrm{model}}(t_i;\boldsymbol\theta_{\mathrm{EIC}})
    \right]^2,
    \label{eq: obj}
\end{equation}
where $R_{\mathrm{exp}}(t_i)$ is the measured bubble radius at time $t_i$ and $N_t$ is the number of radius residuals within the fitting window. Radius histories recorded at $10\,\mu\mathrm{s}$ intervals were interpolated onto a uniform $1\,\mu\mathrm{s}$ grid by piecewise cubic Hermite interpolation, giving ${N_t\sim\mathcal{O}(10^2\text{--}10^3)}$ per event (see Fig.~\ref{fig:SI_EIC_sampling}). Minimization was performed using a derivative-free pattern-search algorithm~\cite{audet2006mesh}.

The broadband linear viscoelastic spectra were reconstructed using one equilibrium modulus $G$ and five Maxwell branches. Branches 1 and 2 were identified from EIC, whereas branches 3--5 were fitted to the oscillatory shear data. The storage modulus, loss modulus, and complex-viscosity magnitude were evaluated from the small-strain generalized Maxwell relations with branch relaxation times $\tau_n=\mu_n/G_n$. The resulting high-frequency spectra are constitutive reconstructions, not direct measurements by oscillatory rheometry.

\section{Measured deformation rates in the slow and inertial regimes}
\label{sec:SI_rates}

\subsection{Slow diffusion-controlled evaporation}

\begin{figure}[h!]
\centering
\includegraphics[width=0.90\textwidth]{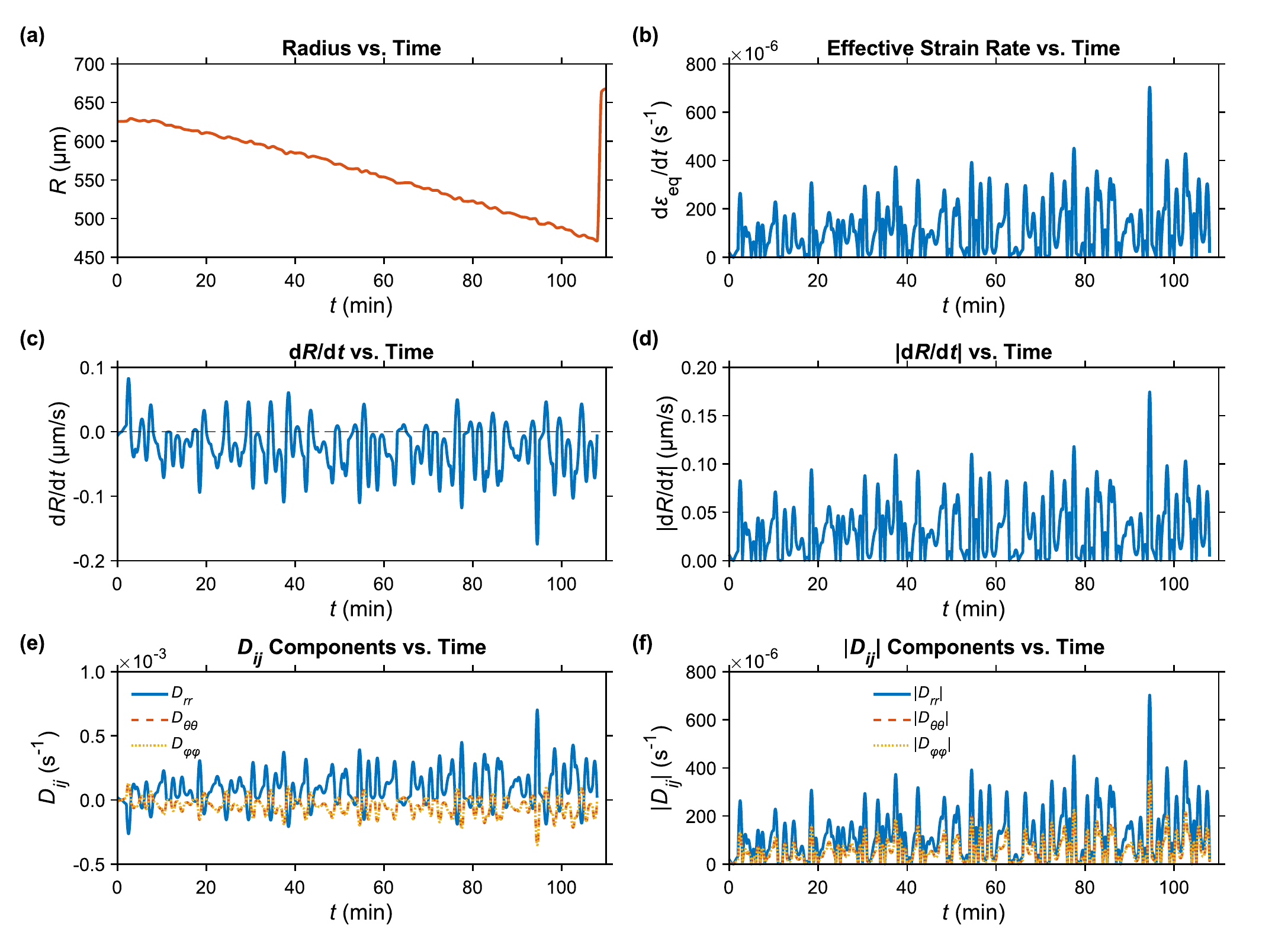}
\caption{\small Equivalent strain-rate analysis during slow evaporation in a
representative 10:1 PDMS specimen. (a) Measured inclusion radius $R(t)$.
(b) Equivalent strain rate $\dot{\varepsilon}_{\mathrm{eq}}$.
(c) Signed radial velocity $\dot R$.
(d) Absolute radial velocity $|\dot R|$.
(e) Components $D_{rr}$, $D_{\theta\theta}$, and $D_{\phi\phi}$.
(f) Absolute values of the corresponding tensor components. Only the
pre-cavitation interval is included in the slow-stage peak analysis.}
\label{fig:SI_slow_10}
\end{figure}

\begin{figure}[h!]
\centering
\includegraphics[width=0.90\textwidth]{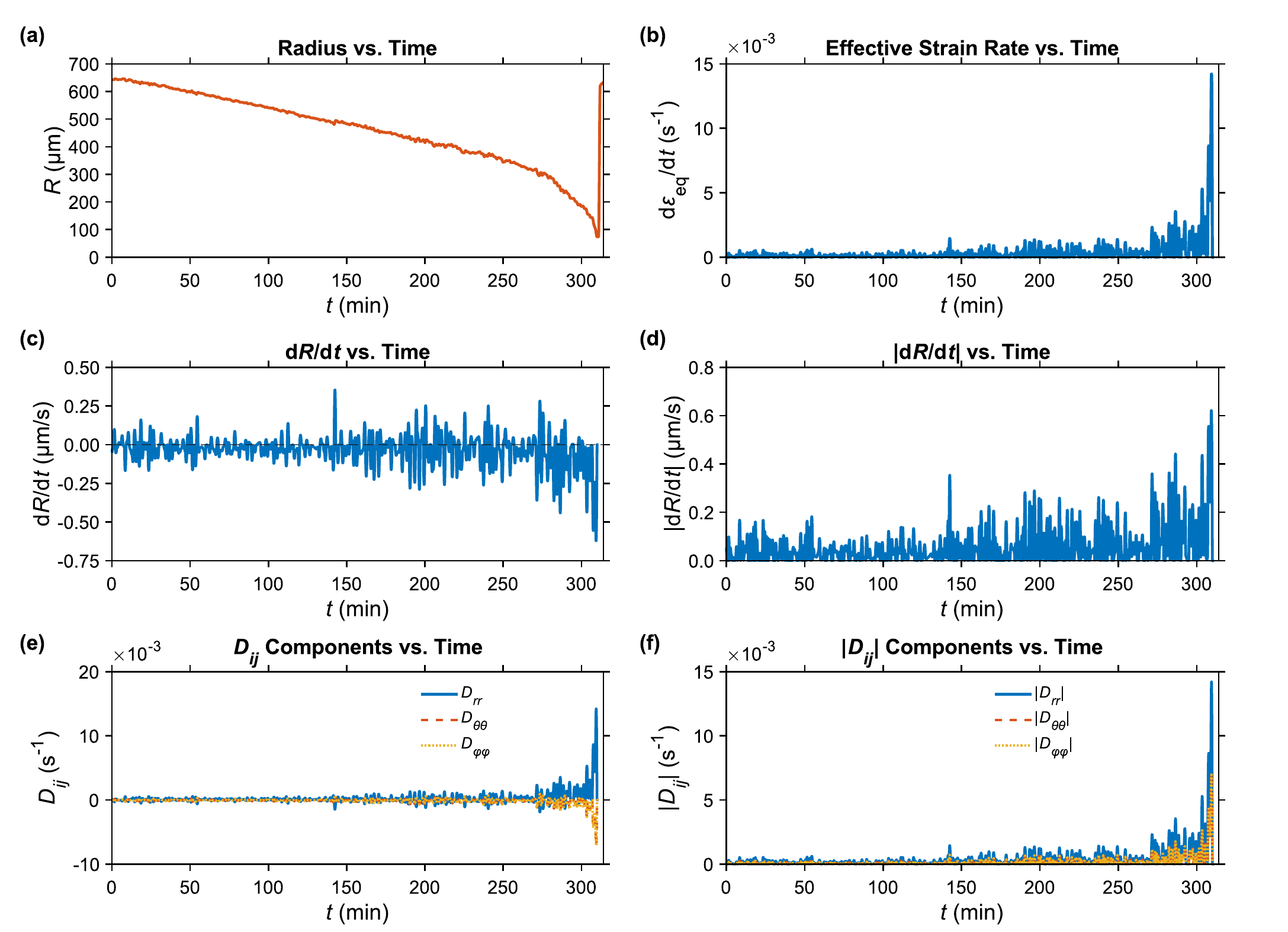}
\caption{\small Equivalent strain-rate analysis during slow evaporation in a
representative 17.5:1 PDMS specimen. (a) Measured inclusion radius.
(b) Equivalent strain rate. (c) Signed radial velocity.
(d) Absolute radial velocity. (e) Components of the rate-of-deformation
tensor. (f) Absolute values of the tensor components. The rapid decrease
in radius near cavitation is accompanied by an increase in the local
equivalent strain rate.}
\label{fig:SI_slow_17}
\end{figure}

Figures~\ref{fig:SI_slow_10} and \ref{fig:SI_slow_17} give the measured
radii, signed and absolute radial velocities, and tensor-derived strain
rates for representative 10:1 and 17.5:1 PDMS specimens. In the 10:1 case,
the inclusion contracts gradually over approximately 110 min
(Fig.~\ref{fig:SI_slow_10}a). The signed radial velocity fluctuates around
a small negative mean, as expected for a slowly shrinking inclusion.
The nonzero components obey
$D_{rr}=-2D_{\theta\theta}=-2D_{\phi\phi}$ under the spherical assumption.

For the 17.5:1 specimen, the inclusion undergoes a greater contraction over
approximately 300 min (Fig.~\ref{fig:SI_slow_17}a). The calculated local
rate increases near the end of this stage, due both to increased boundary
speed and to the decreasing radius in the ratio $|\dot R|/R$. As this
specimen develops pronounced nonspherical deformation, its late-stage
rates have additional geometric uncertainty not represented by
\eqref{eq:SI_eps_wall}.

\subsection{Transient inertial cavitation}
\label{sec:SI_rates_fast}

\begin{figure}[h!]
\centering
\includegraphics[width=0.90\textwidth]{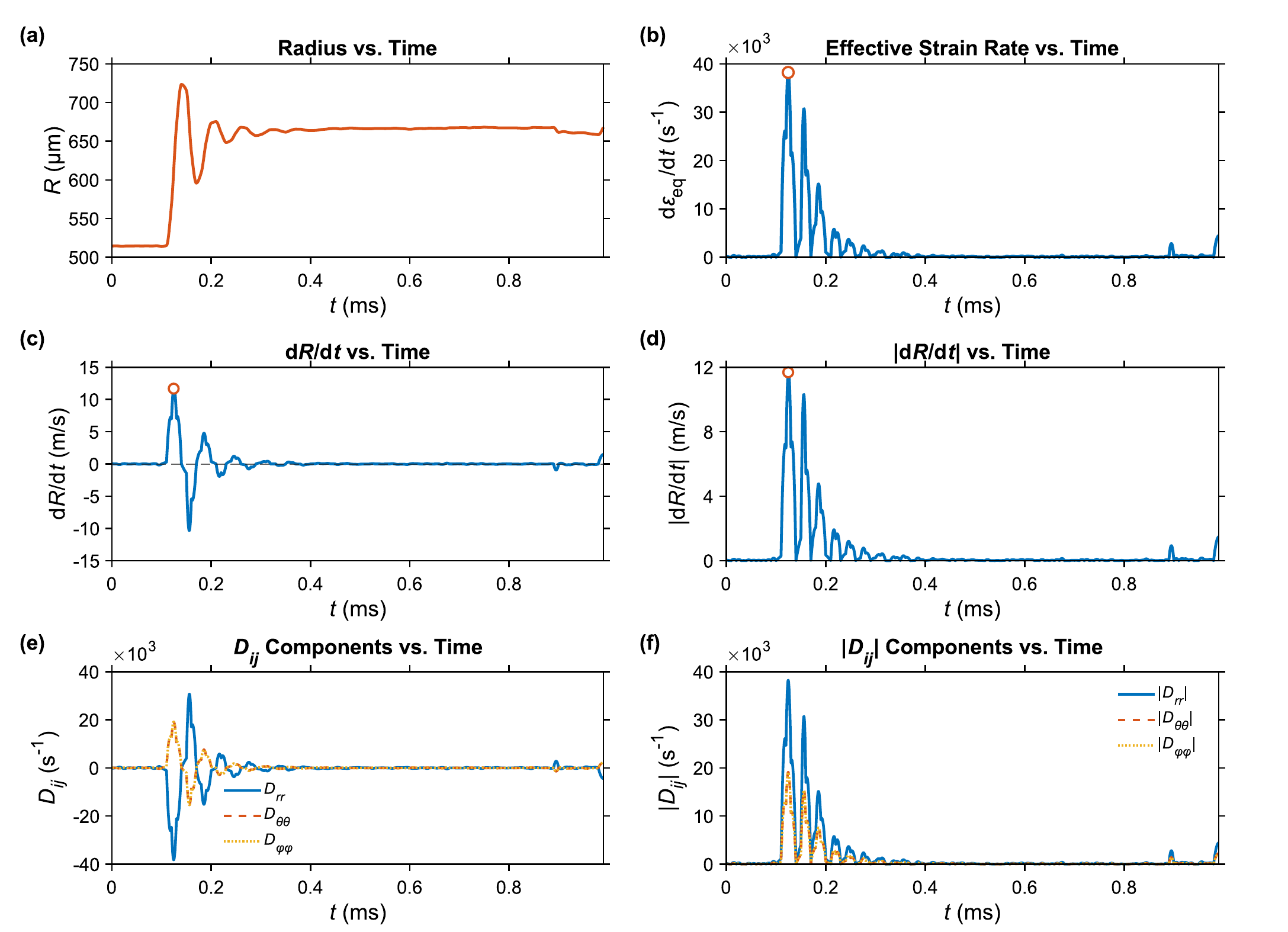}
\caption{\small Equivalent strain-rate analysis during inertial cavitation in a
representative 10:1 PDMS specimen. (a) Measured radius history showing
rapid expansion and damped oscillations. (b) Equivalent strain rate,
with the peak indicated by a circle. (c) Signed radial velocity.
(d) Absolute radial velocity. (e) Components $D_{rr}$,
$D_{\theta\theta}$, and $D_{\phi\phi}$. (f) Absolute values of the
corresponding tensor components.}
\label{fig:SI_fast_10}
\end{figure}

\begin{figure}[h!]
\centering
\includegraphics[width=0.90\textwidth]{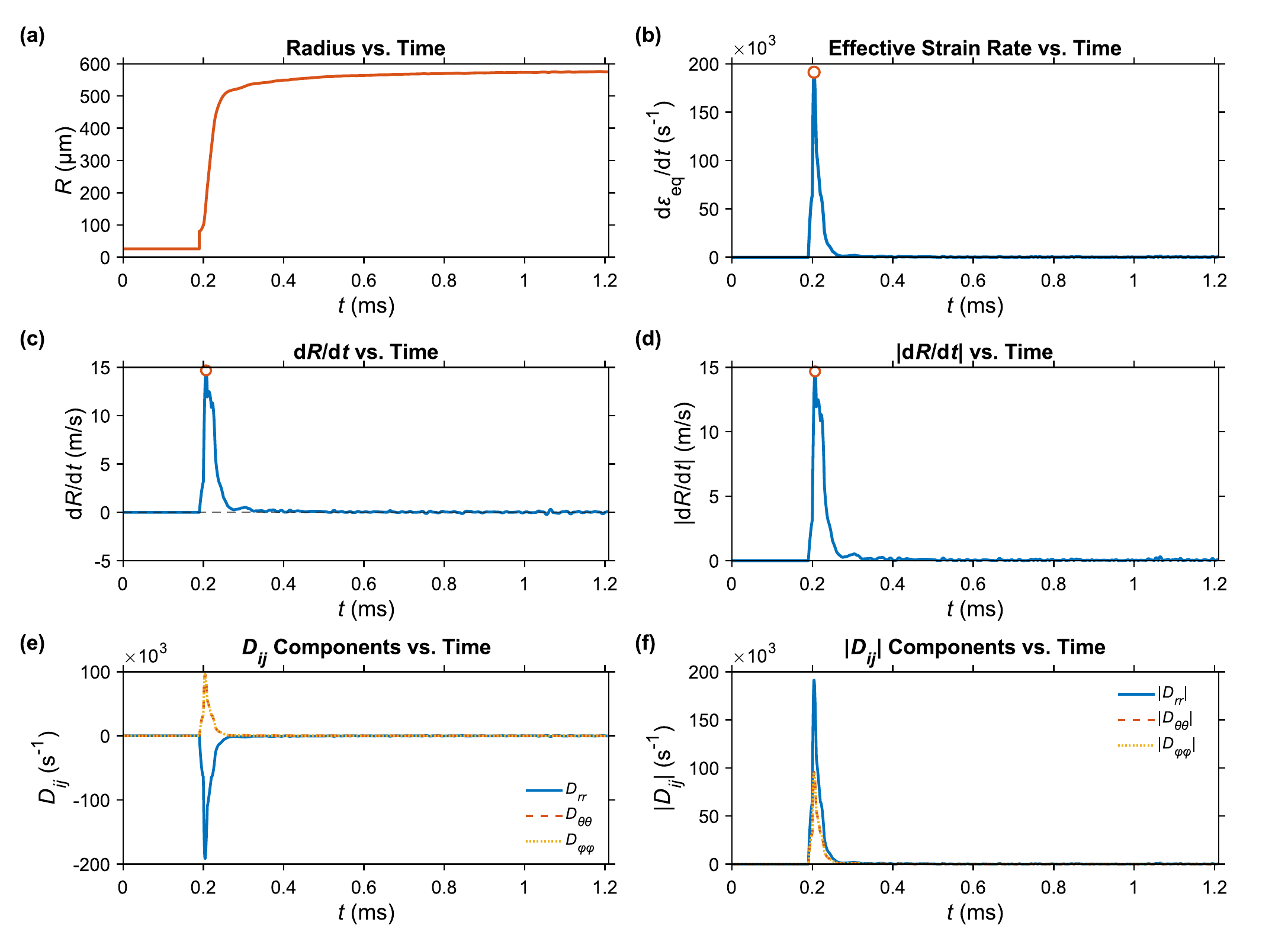}
\caption{\small Equivalent strain-rate analysis during inertial cavitation in a
representative 17.5:1 PDMS specimen. (a) Measured radius history during
rapid expansion. (b) Equivalent strain rate, with the peak indicated by
a circle. (c) Signed radial velocity. (d) Absolute radial velocity.
(e) Components of the rate-of-deformation tensor. (f) Absolute values
of the corresponding tensor components. The response approaches its
final radius with relatively weak subsequent oscillation.}
\label{fig:SI_fast_17}
\end{figure}

Figures~\ref{fig:SI_fast_10} and \ref{fig:SI_fast_17} show the corresponding
analyses for the rapid post-nucleation response. In 10:1 PDMS, the cavity
expands sharply and undergoes damped oscillations. The radial velocity and
components of $\mathbf D$ alternate in sign during successive expansion and
contraction, while $\dot\varepsilon_{\mathrm{eq}}$ remains nonnegative.
The largest local rates occur during the initial expansion and the earliest
oscillations.

In the 17.5:1 specimen, the radius increases rapidly and then approaches its
final value with much weaker subsequent oscillation. Its equivalent
strain-rate history contains a pronounced peak around the initial expansion
(Fig.~\ref{fig:SI_fast_17}b). Both representative specimens reach local
strain-rate magnitudes substantially exceeding those observed during
slow evaporation.

\subsection{Comparison across four PDMS formulations}
\label{sec:SI_statistics}

For each formulation, three EIC experiments were used to calculate the
mean and sample standard deviation of the peak rates in the slow and fast
stages. The definitions are
\begin{align}
 \overline{\dot\varepsilon}_{\mathrm{eq,peak}}
 &=\frac{1}{n}\sum_{k=1}^{n}\dot\varepsilon_{\mathrm{eq,peak}}^{(k)},
 \label{eq:SI_mean}\\
 s_{\mathrm{peak}}
 &=\sqrt{\frac{1}{n-1}\sum_{k=1}^{n}
 \left(\dot\varepsilon_{\mathrm{eq,peak}}^{(k)}-
 \overline{\dot\varepsilon}_{\mathrm{eq,peak}}\right)^2}.
 \label{eq:SI_sd}
\end{align}
Table~\ref{tab:SI_peak} reports the original mean and standard deviation
values, together with the ratio of the two mean peak rates calculated from
them. Across the four formulations, the mean peak rates are
$3.03\times10^{-4}$--$8.19\times10^{-3}$~s$^{-1}$ before nucleation and
$1.75\times10^{4}$--$2.19\times10^{5}$~s$^{-1}$ after nucleation.
Within each formulation, the ratio of the mean fast- to slow-stage peaks
is approximately $2.7\times10^7$--$6.2\times10^7$, corresponding to
roughly seven to eight orders of magnitude. The larger scatter in the
more compliant formulations, particularly during inertial expansion,
should be considered when interpreting their formulation dependence.

\begin{table}[htbp]
\centering
\caption{\textbf{Peak local equivalent strain rates in PDMS.} Mean and
sample standard deviation (SD) of peak values from three EIC experiments
per formulation and stage. The final column is the ratio of the fast-stage
mean to the slow-stage mean, calculated from the supplied data.}
\label{tab:SI_peak}
\small
\begin{tabular}{@{}lrrr@{}}
\toprule
PDMS ratio & Slow peak strain rate (s$^{-1}$)
 & Fast peak strain rate (s$^{-1}$) & Fast/slow ratio \\
\midrule
10:1 & $(7.53\pm4.82)\times10^{-4}$
     & $(4.67\pm0.703)\times10^{4}$ & $6.20\times10^7$ \\
12:1 & $(3.03\pm1.26)\times10^{-4}$
     & $(1.75\pm1.36)\times10^{4}$ & $5.78\times10^7$ \\
17.5:1 & $(8.19\pm7.53)\times10^{-3}$
       & $(2.19\pm1.93)\times10^{5}$ & $2.67\times10^7$ \\
25:1 & $(5.31\pm4.60)\times10^{-3}$
     & $(1.77\pm2.23)\times10^{5}$ & $3.33\times10^7$ \\
\bottomrule
\end{tabular}
\end{table}

\section{Comparison of constitutive models for transient cavitation}
\label{sec:SI_model_comparison}

\begin{figure}[h!] 
    \centering
    \includegraphics[width=.8\linewidth]{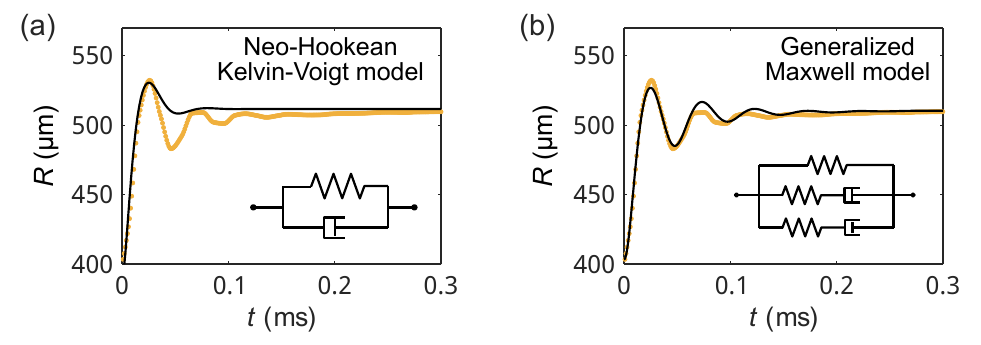} 
    \caption{\small \textbf{Constitutive-model comparison for a representative EIC transient.} Measured cavity-radius history and model predictions for
(a) a neo-Hookean Kelvin--Voigt solid and (b) a generalized Maxwell solid.
The generalized Maxwell representation more closely follows the sequence of
damped oscillations in the illustrated case.}
    \label{fig:SI_constitutive_compare}
\end{figure}

Figure~\ref{fig:SI_constitutive_compare} compares the transient cavity
radius obtained using a neo-Hookean Kelvin--Voigt representation with that
obtained using a generalized Maxwell representation. Both capture the
initial rapid expansion in this representative event. Differences arise
during the subsequent oscillations and their decay: the generalized Maxwell
model follows the measured sequence more closely, whereas the
Kelvin--Voigt model exhibits a different damping history. The comparison
illustrates why a constitutive description with multiple relaxation
branches is useful for interpreting EIC transients. It does not, by itself,
establish the uniqueness of the identified Maxwell parameters or rule out
other viscoelastic model forms.

\section{Comparison of EIC-derived, rheometry-derived, and combined Maxwell models}
\label{sec:SI_rheology_model_comparison}

The broadband response in the main text is obtained from a single generalized
Maxwell model whose parameters come from two complementary measurements.
The equilibrium shear modulus $G$ is determined from shear rheometry and is
shared by all descriptions. Two non-equilibrium branches
($G_1,G_2,\mu_1,\mu_2$) are identified from transient EIC experiments, and
three additional branches ($G_3$--$G_5$, $\mu_3$--$\mu_5$) are identified from
oscillatory shear rheometry. For small-amplitude oscillatory shear, the
storage and loss moduli of the combined model are
\begin{equation}
 G'(\omega)=G+\sum_{n=1}^{5}G_n\frac{(\omega\tau_n)^2}{1+(\omega\tau_n)^2},\qquad
 G''(\omega)=\sum_{n=1}^{5}G_n\frac{\omega\tau_n}{1+(\omega\tau_n)^2},
 \label{eq:SI_maxwell_moduli}
\end{equation}
with $\tau_n=\mu_n/G_n$ and $|\eta^*(\omega)|=\sqrt{G'^2+G''^2}/\omega$.
The EIC-derived model retains only branches 1--2, and the rheometry-derived
model retains only branches 3--5; both include the same equilibrium modulus $G$.

\begin{figure}[h!]
    \centering
    \includegraphics[width=0.84 \textwidth]{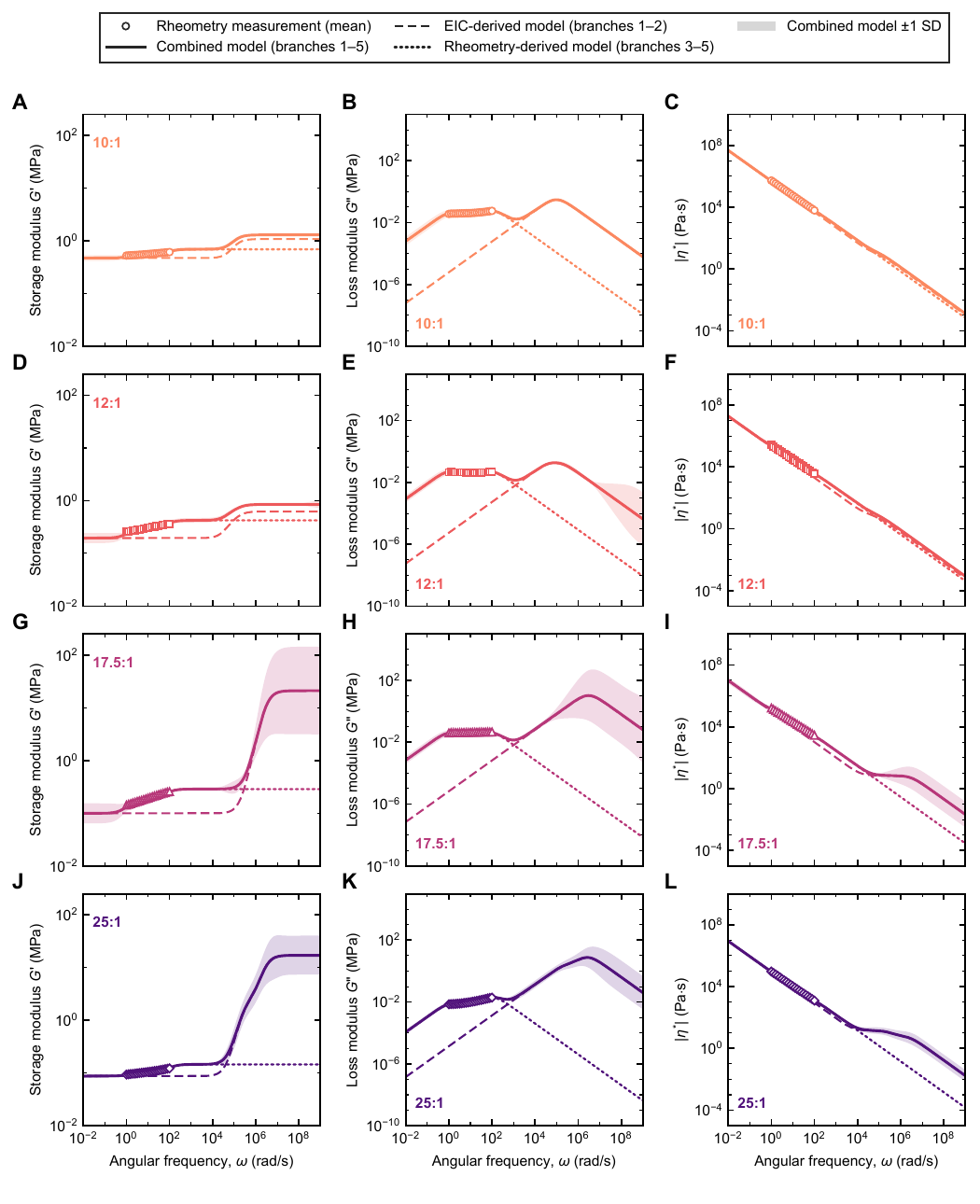}
    \caption{\small \textbf{Comparison of the combined five-branch model with the EIC-derived and rheometry-derived models.} Broadband (A, D, G, J) storage modulus \(G'(\omega)\), (B, E, H, K) loss modulus \(G''(\omega)\), and (C, F, I, L) magnitude of complex viscosity \(|\eta^*(\omega)|\) for PDMS formulations with base-to-curing-agent ratios of (A--C) 10:1, (D--F) 12:1, (G--I) 17.5:1, and (J--L) 25:1. All descriptions share the equilibrium shear modulus \(G\) determined from shear rheometry. Solid curves represent the combined five-branch model (branches 1--5); dashed curves represent the EIC-derived model (branches 1--2: \(G_1,G_2,\mu_1,\mu_2\)); and dotted curves represent the rheometry-derived model (branches 3--5: \(G_3\)--\(G_5\), \(\mu_3\)--\(\mu_5\)). All model curves are evaluated with the mean fitted parameters. Shaded bands indicate \(\pm1\) standard deviation (log scale) of the combined-model response, computed from all pairings of individual EIC events (\(n=3\)) and individually fitted rheometry specimens (\(n=7, 7, 5, 5\) for 10:1, 12:1, 17.5:1, and 25:1, respectively). Open symbols indicate the geometric mean of the oscillatory shear-rheometry measurements obtained at \(\gamma_0 = 5\%\) over 1--100 \(\mathrm{rad\,s^{-1}}\) at \(80^\circ\mathrm{C}\).}
    \label{fig:SI_rheology_model_comparison}
\end{figure}

Figure~\ref{fig:SI_rheology_model_comparison} compares the three descriptions
separately for each formulation. All curves are evaluated with the mean
fitted parameters. The uncertainty of the combined model is estimated by
evaluating \eqref{eq:SI_maxwell_moduli} for every pairing of an individual EIC
event ($n=3$) with an individually fitted rheometry specimen ($n=7$, 7, 5, and
5 for 10:1, 12:1, 17.5:1, and 25:1, respectively), keeping the jointly fitted
parameters of each event and specimen together. The shaded bands show
$\pm1$ standard deviation of $\log_{10}$ of these responses, centered on the
mean-parameter curve.

Within the experimentally accessible window (1--100~rad\,s$^{-1}$), the
combined and rheometry-derived models nearly coincide and agree with the
measured moduli, whereas the EIC-derived model alone underestimates
$G''$ by several orders of magnitude. Conversely, at frequencies above
approximately $10^{4}$~rad\,s$^{-1}$, the combined response departs from the
rheometry-derived model and is governed by the EIC-identified branches. The
two data sources therefore constrain complementary frequency ranges, and
neither two-branch description alone reproduces the broadband response.
The uncertainty band widens at high frequencies, particularly for the 17.5:1
and 25:1 formulations, reflecting the event-to-event scatter of the
EIC-identified parameters.

\begin{figure}[h!]
    \centering
    \includegraphics[width=0.90\textwidth]{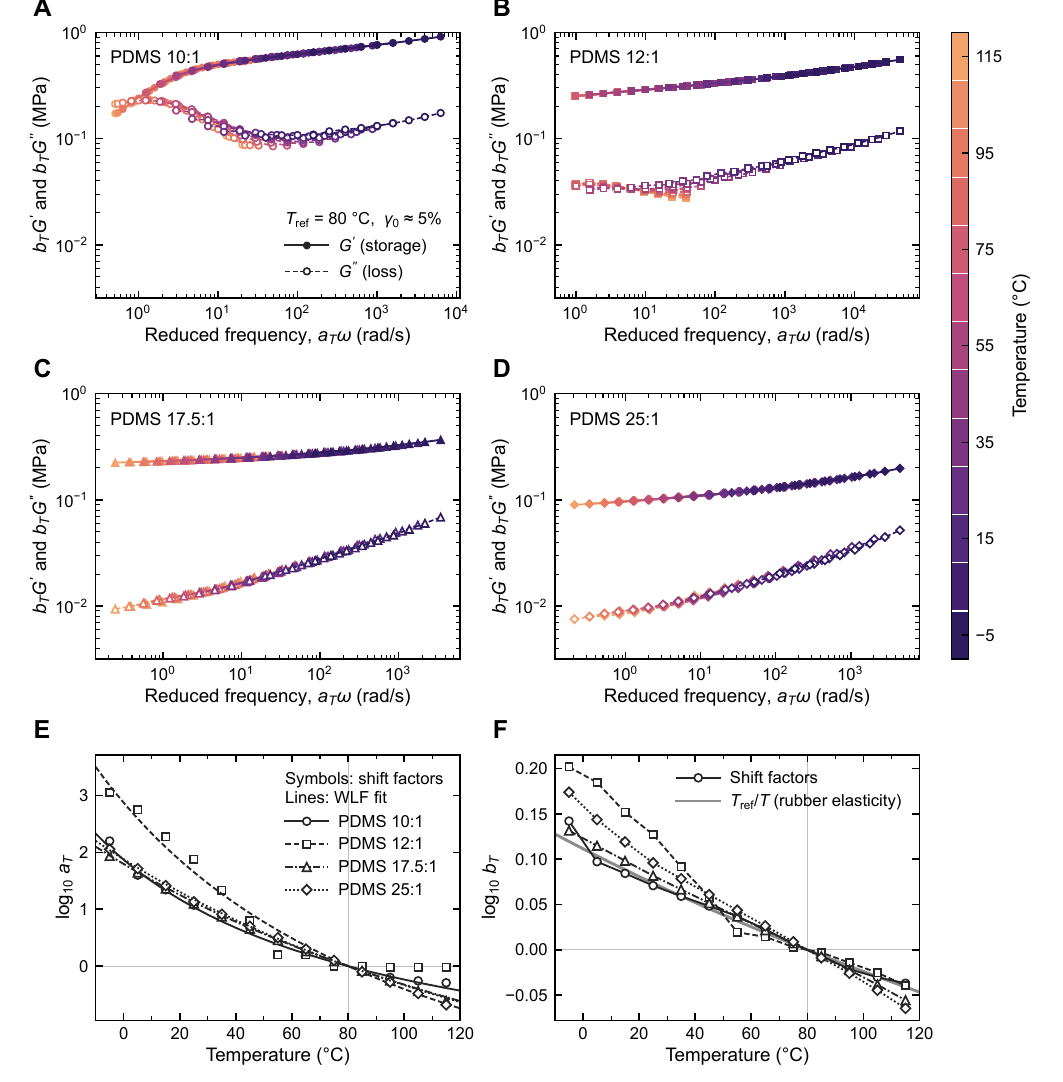}
    \caption{\small \textbf{Time--temperature superposition of PDMS at $T_{\mathrm{ref}}=80^\circ\mathrm{C}$.} (A--D) Master curves of the shifted storage modulus $b_TG'$ (filled symbols, solid lines) and loss modulus $b_TG''$ (open symbols, dashed lines) versus reduced angular frequency $a_T\omega$ for base-to-curing-agent ratios of (A) 10:1, (B) 12:1, (C) 17.5:1, and (D) 25:1. Frequency sweeps (1--40~rad\,s$^{-1}$, $\gamma_0\approx5\%$) were performed at temperatures from $-5$ to $115^\circ\mathrm{C}$ (symbol color). The shift factors were determined from $G'$ and applied unchanged to $G''$. (E) Horizontal shift factors $a_T$ (symbols) and WLF fits (lines; coefficients in Table~\ref{tab:SI_WLF}). (F) Vertical shift factors $b_T$ (symbols) compared with the entropic-elasticity estimate $T_{\mathrm{ref}}/T$ (gray line). The same data referenced to $25^\circ\mathrm{C}$ are shown in Fig.~\ref{fig:SI_TTS_master_curves_25C}.}
    \label{fig:SI_TTS_master_curves}
\end{figure}

\section{Time--temperature superposition of oscillatory shear data}
\label{sec:SI_TTS}

To examine the frequency dependence of the PDMS formulations beyond the
directly accessible window of the rheometer, oscillatory frequency sweeps
(1--40~rad\,s$^{-1}$, $\gamma_0\approx5\%$) were performed at 13 temperatures
between $-5$ and $115^\circ\mathrm{C}$ in $10^\circ\mathrm{C}$ increments and
combined by time--temperature superposition (TTS). Each isotherm was shifted
horizontally by $a_T$ and vertically by $b_T$,
\begin{equation}
 \omega_r=a_T\,\omega,\qquad
 G'_r=b_T\,G',\qquad G''_r=b_T\,G'',
 \label{eq:SI_TTS}
\end{equation}
with $a_T=b_T=1$ at the reference temperature $T_{\mathrm{ref}}$. The shift
factors were determined at $T_{\mathrm{ref}}=25^\circ\mathrm{C}$ by
overlapping $\log G'$ of adjacent isotherms only and were then applied
unchanged to $G''$. Master curves are reported at two reference
temperatures: $25^\circ\mathrm{C}$, a measured temperature
(Fig.~\ref{fig:SI_TTS_master_curves_25C}), and $80^\circ\mathrm{C}$, the
temperature of the EIC experiments and of the rheological measurements in
the main text (Fig.~\ref{fig:SI_TTS_master_curves}). Because
$80^\circ\mathrm{C}$ lies between two measured temperatures, the shift
factors were re-referenced by subtracting $\log a_T$ and $\log b_T$ at
$80^\circ\mathrm{C}$, obtained by linear interpolation between $75$ and
$85^\circ\mathrm{C}$. The two sets of master curves therefore have identical
shapes and differ only by a rigid shift along both axes.

The temperature dependence of $a_T$ was described by the
Williams--Landel--Ferry (WLF) equation,
\begin{equation}
 \log_{10}a_T=-\frac{C_1\,(T-T_{\mathrm{ref}})}{C_2+T-T_{\mathrm{ref}}},
 \label{eq:SI_WLF}
\end{equation}
with the fitted coefficients listed in Table~\ref{tab:SI_WLF}. The
coefficients were fitted at $T_{\mathrm{ref}}=25^\circ\mathrm{C}$ and
transformed exactly to $80^\circ\mathrm{C}$ using
$C_2'=C_2+\Delta T_{\mathrm{ref}}$ and $C_1'=C_1C_2/C_2'$, so the fit
quality is the same at both reference temperatures. At
$T_{\mathrm{ref}}=80^\circ\mathrm{C}$, the vertical shift factors follow the
entropic-elasticity estimate $b_T\simeq T_{\mathrm{ref}}/T$ (temperatures in
K) to within 0.007--0.04 decade.

Figures~\ref{fig:SI_TTS_master_curves} and \ref{fig:SI_TTS_master_curves_25C}
show that $G'$ collapses onto a single master curve for all four
formulations, extending the accessible frequency range by approximately three
orders of magnitude. With the same shift factors, $G''$ also superposes,
except at the lowest reduced frequencies of the 10:1 and 12:1 formulations,
where $G''$ is small relative to $G'$.

\begin{table}[htbp]
\centering
\caption{\textbf{WLF coefficients at $T_{\mathrm{ref}}=25$ and $80^\circ\mathrm{C}$.}
RMSE is the root-mean-square deviation of $\log_{10}a_T$ from
\eqref{eq:SI_WLF}; it is identical at both reference temperatures.}
\label{tab:SI_WLF}
\small
\begin{tabular}{@{}cccccc@{}}
\toprule
 & \multicolumn{2}{c}{$T_{\mathrm{ref}}=25^\circ\mathrm{C}$}
 & \multicolumn{2}{c}{$T_{\mathrm{ref}}=80^\circ\mathrm{C}$} & \\
\cmidrule(lr){2-3}\cmidrule(lr){4-5}
PDMS ratio & $C_1$ & $C_2$ ($^\circ$C) & $C_1$ & $C_2$ ($^\circ$C) & RMSE ($\log_{10}a_T$) \\
\midrule
10:1   & 3.44 & 127.9 & 2.41 & 182.9 & 0.054 \\
12:1   & 6.27 & 153.8 & 4.62 & 208.8 & 0.309 \\
17.5:1 & 7.01 & 287.2 & 5.88 & 342.2 & 0.020 \\
25:1   & 7.01 & 273.5 & 5.83 & 328.5 & 0.045 \\
\bottomrule
\end{tabular}
\end{table}

\newpage 
\bibliographystyle{unsrtnat}
\bibliography{reference}